%% file: LogTransform.tex
\documentclass[
    aip,
    jcp,
    amsmath,
    amssymb,
    reprint
]{revtex4-1}

\usepackage[utf8]{inputenc}
\usepackage{graphicx}
\usepackage{dcolumn}
\usepackage{bm}
\usepackage[T1]{fontenc}
\usepackage{mathptmx}
\usepackage{etoolbox}
\usepackage{
    amsthm,
    dsfont,
    xcolor,
    mathtools,
    enumitem,
    nicefrac,
    array,
    tabularx,
    todonotes,
    threeparttable
}

\usepackage[normalem]{ulem}
\input{commands}

\usepackage{makecell}
\usepackage{colortbl}
\newcommand{\graymidrule}[1]{\arrayrulecolor{gray!45}\cmidrule[0.3pt](l){#1}\arrayrulecolor{black}}

\usepackage[
    pdffitwindow=false,
    plainpages=false,
    pdfpagelabels=true,
    bookmarks=false,
    colorlinks=true,
    linkcolor=blue,
    urlcolor=blue!30!black,
    citecolor=green!50!black
]{hyperref}

\graphicspath{{pics_LT/}}

\newcommand\restr[2]{{\left.\kern-\nulldelimiterspace
#1\vphantom{\big|}\right|_{#2}}}

\makeatletter
\renewcommand*\env@matrix[1][*\c@MaxMatrixCols c]{%
  \hskip -\arraycolsep
  \let\@ifnextchar\new@ifnextchar
  \array{#1}}
\makeatother

\mathtoolsset{centercolon}

\allowdisplaybreaks

\makeatletter
\def\blfootnote{\gdef\@thefnmark{}\@footnotetext}
\makeatother

\makeatletter
\def\@email#1#2{%
 \endgroup
 \patchcmd{\titleblock@produce}
  {\frontmatter@RRAPformat}
  {\frontmatter@RRAPformat{\produce@RRAP{*#1\href{mailto:#2}{#2}}}\frontmatter@RRAPformat}
  {}{}
}%
\makeatother

\begin{document}

\title{Kinetic Analysis of Classical Molecular Dynamics using Quantum Monte Carlo}

\author{Luís Tadeu Nascimento Pires}
\affiliation{Max Planck Institute for Dynamics of Complex Technical Systems, Magdeburg, Germany}
\affiliation{Univ Toulouse, CNRS, LAAS-CNRS, Toulouse, France}

\author{Stefan Klus}
\affiliation{Heriot--Watt University, Edinburgh, United Kingdom}

\author{Feliks Nüske}
\affiliation{Max Planck Institute for Dynamics of Complex Technical Systems, Magdeburg, Germany}
\affiliation{Univ Toulouse, CNRS, LAAS-CNRS, Toulouse, France}

\begin{abstract}
\input{sections/abstract}
\end{abstract}

\maketitle

\section{Introduction}
 
Molecular dynamics (MD) simulations (see, e.g., \cite{frenkel_understanding_2002}) are a powerful tool for studying the statistical and dynamic properties of matter at the atomistic scale, with numerous applications in physics, chemistry, biology and materials science. However, MD is computationally demanding, as simulations tend to get stuck for long times in meta-stable basins of the potential energy driving the simulation. This is also known as the \emph{sampling problem}. Established approaches to circumvent this problem include, among others, biased simulations~\cite{torrie_nonphysical_1977, laio_escaping_2002, voter_parallel_1998, henin_enhanced_2022}, coarse-grained (CG) simulations~\cite{dasLowdimensionalFreeenergyLandscapes2006a,rohrdanzDiscoveringMountainPasses2013a}, and generative modeling~\cite{noe_boltzmann_2019,schreiner_implicit_2023,lewis_scalable_2024}. Each of these have shown great promise, but also raise new challenges and open problems.

The goal of MD is to explore, ideally, the potential energy landscape defined by the quantum mechanical Born--Oppenheimer surface. The true energy surface is typically approximated using empirical\cite{huang_charmm36m_2017, tian_ff19sb_2020}, or more recently, machine-learned potentials\cite{Parrinello2007, Zhang2017, MACE2025}. While large amounts of quantum calculations are used to fit these surrogate potentials,mostly employing density functional theory (DFT), the simulations themselves employ classical equations of motion, such as deterministic or stochastic differential equations. In this paper, we explore ways of employing quantum simulation methods at the level of MD itself. 

The starting point for our approach is the infinitesimal generator (or Koopman generator) of the MD. Generators provide a statistical view of the dynamics, as they describe the time-evolution of expectation values. Because of its statistical interpretation, the generator is also a central object for approaches based on Koopman learning~\cite{koopmanHamiltonianSystemsTransformation1931b,mezic_spectral_2005, williams_data-driven_2015}, a powerful machine-learning framework for dynamical systems. Applications of Koopman learning to the generator include Refs.~\onlinecite{mauroy_linear_2016,klus_data-driven_2020,zhang_solving_2022,devergne_learning_2024,devergne_slow_2025,donati_variational_2026}. Importantly, the same methods can also be used to analyze kinetic properties of CG models, thus providing a rigorous data-driven bridge between different levels of resolution~\cite{klus_data-driven_2020,nuske_spectral_2021,nateghi_consistent_2025}.

From an analytical perspective, the generator is closely related to the \emph{Witten Laplacian}. The Witten Laplacian exactly preserves the spectrum of the generator and is therefore a highly valuable tool for its analysis. It has enabled extensive theoretical analysis of metastable stochastic dynamics, including the convergence of Monte-Carlo estimators, asymptotic estimates of transition rates at low temperatures, or large-deviations estimates. We refer to the textbook~\cite{bakry_analysis_2014} or the review~\cite{lelievre_partial_2016} and references therein for more information on the vast literature on this topic. The Witten Laplacian (or Witten Hamiltonian) is a Schrödinger operator of the form
\begin{equation*}
    \cH \phi = -\frac{1}{2} \Delta \phi + V_q \phi,
\end{equation*}
where $V_q$ is derived from the molecular potential energy. In this paper, we call $V_q$ the conjugate quantum potential, to distinguish it from the molecular potential energy.

While the Witten Laplacian has been central to analytical study, it has rarely been used for numerical approximation or machine learning. Data-driven learning methods for $\cH$ were considered for model problems in~\cite{klus_kernel-based_2020}, while its close relation to optimal control problems was exploited in~\cite{klus_koopman_2022}. Using the Witten Laplacian to accelerate generation of equilibrium samples was recently investigated in~\cite{leng_operator-level_2026}. In this paper, we explore the use of the Witten Laplacian as a computational tool to analyze the dynamics of MD simulations. Our contributions are as follows:
\begin{enumerate}
    \item We establish that Witten Laplacians can be rigorously defined for coarse-grained models based on the Mori--Zwanzig projection~\cite{zwanzigMemoryEffectsIrreversible1961,moriTransportCollectiveMotion1965a,legollEffectiveDynamicsUsing2010a,zhang_effective_2016}, thus providing a consistent quantum-mechanical description across levels of resolution.
    \item We show that Diffusion Monte Carlo (DMC)~\cite{foulkes_quantum_2001,austin_quantum_2012}, a highly accurate and parallelizable simulation method for quantum systems, can be applied to these Laplacians to produce samples from the molecular equilibrium distribution.
    \item We demonstrate how these samples can be used as input data for Koopman learning, enabling analysis of the kinetic properties of the molecular system at the selected level of resolution.
\end{enumerate}
We proceed by first introducing the required theoretical concepts in Section~\ref{sec:md_koopman}, before introducing the Witten Laplacian and its properties in Section~\ref{sec:log_transform}. We describe algorithmic approaches in Section~\ref{sec:algorithms}. In Section~\ref{sec:results}, we first illustrate conjugate quantum potentials associated with $\cH$, and the use of the DMC method for low-dimensional benchmark problems. We then show how the combination of CG modeling, DMC simulations, and kinetic analysis can be employed to study CG dynamics for the alanine dipeptide and deca alanine peptides. We conclude by discussing the implications of these results for coarse-grained kinetic modeling and outlining directions for future work.

\section{Classical Molecular Dynamics and Generators}
\label{sec:md_koopman}
We begin by describing classical molecular dynamics simulations and the associated generator. Then we discuss how projecting the full-space generator onto a set of reaction coordinates yields an effective coarse-grained diffusion.

\subsection{Full-Space Resolution}
We model classical molecular dynamics as a reversible diffusion process at temperature $T$  governed by a potential energy function $V$. The standard example is the overdamped Langevin equation
\begin{equation}
\label{eq:langevin_sde}
    \diff \BX_t = -\nabla V(\BX_t) \ts \diff t + \sqrt{2\beta^{-1}} \ts \diff \BB_t,
\end{equation}
where $\beta = (k_B T)^{-1}$ is the inverse temperature. The steady-state (equilibrium) distribution is the Boltzmann distribution
\begin{equation}
\label{eq:boltzmann_dist}
    \diff \mu(\bx) = \frac{1}{Z(\beta)} \exp(-\beta V(\bx)) \ts\diff \bx.
\end{equation}
with partition function $Z(\beta)$. A more general reversible diffusion could include a state-dependent diffusion field \mbox{$\BA \colon \R^d \to \R^{d \times d}$}:
\begin{equation}
\begin{split}
\label{eq:reversible_sde}
    \diff \BX_t = &\left[\frac{1}{\beta} \nabla \cdot \BA(\BX_t) - \BA(\BX_t)\nabla V(\BX_t)\right] \ts \diff t \\ &+ \sqrt{2\beta^{-1}} \BA^{\nicefrac{1}{2}}(\BX_t) \ts \diff \BB_t.
\end{split}
\end{equation}
In all of our examples, the full-state dynamics will simply be Langevin dynamics~\eqref{eq:langevin_sde} at constant diffusion. However, as soon as we transition to a coarse-grained resolution, a fully state-dependent diffusion field may appear. Therefore, we keep the presentation general.

The Koopman generator is a second-order partial differential operator, which governs the time evolution of expectation values under the dynamics~\eqref{eq:reversible_sde}. It can be explicitly written in divergence form as
\begin{align}
\label{eq:gen_divergence_form}
    \cL\phi &= \frac{1}{\beta}e^{\beta V}\nabla\cdot\left(e^{-\beta V} \BA \nabla \phi\right).
\end{align}
Its adjoint with respect to the standard inner product on $L^2(\R^d)$ is the Fokker--Planck operator, which describes the evolution of probability densities:
\begin{equation*}
    \cL^\dagger f = \frac{1}{\beta}\nabla \cdot \left( e^{-\beta V}\BA \nabla(e^{\beta V}\rho)\right).
\end{equation*}
For the special case of Langevin dynamics, these operators simplify to
\begin{align*}
    \cL\phi &= -\nabla V\cdot \nabla \phi + \frac{1}{\beta}\Delta \phi, \\
    \cL^\dagger f &= \nabla \cdot (\nabla V f) + \frac{1}{\beta}\Delta f.
\end{align*}
Key quantities of interest are eigenvalues $ -\kappa_j $ and eigenfunctions $ \varphi_j $ of the Koopman generator such that
\begin{equation}
\label{eq:eigenmodes_full_gen}
	\cL \varphi_j = -\kappa_j \varphi_j.
\end{equation}
The eigenvalues $\kappa_j$ are real-valued and non-negative by convention, where $\kappa_0 = 0$ and $\kappa_j > 0$ for $j \geq 1$. The corresponding eigenfunctions $\varphi_j$ encode long-lived (metastable) states and transition mechanisms between them.

\subsection{Coarse-Grained Dynamics}
Instead of the full atomistic representation, we can also consider molecular dynamics at a coarse-grained (CG) resolution. We treat the choice of CG resolution in full generality, including nonlinear CG descriptors.

Starting from a general reversible process~\eqref{eq:reversible_sde} with Boltzmann distribution $\mu$ as in~\eqref{eq:boltzmann_dist}, we consider a reaction coordinate (RC) $\xi \colon \R^d \to \R^k$ with $k \leq d$, which transforms the system state space to a lower-dimensional representation (CG space or RC space). We denote coordinates in CG space by $\bz$ as opposed to the full space coordinates $\bx$. The free energy or potential of mean force (PMF) $F$ is defined by
    \begin{equation*}
   	\begin{split}
        F(\bz) &= -\frac{1}{\beta}\log\left[\int_{\R^d} \exp(-\beta V(\bx)) \delta(\xi(\bx) - \bz)\ts\diff \bx \right],
    \end{split}
    \end{equation*}
where $\delta$ denotes the $k$-dimensional Dirac delta distribution, which restricts the integral to configurations $\bx$ satisfying $\xi(\bx)=\bz$.
The PMF, by definition, is the potential for the Boltzmann distribution in RC space, which is given by
\begin{equation*}
    \diff \nu(\bz) \sim \exp(-\beta F(\bz)) \ts\diff \bz.
\end{equation*}
Then, the Zwanzig projector~\cite{zwanzigMemoryEffectsIrreversible1961,moriTransportCollectiveMotion1965a} takes the average of a function on full space over each level set of the CG map:
\begin{equation}
    \label{eq:def_zwanzig_proj}
    \cP \phi(\bz) := e^{\beta F(\bz)} \int_{\R^d} \phi(\bx) e^{-\beta V(\bx)} \delta(\xi(\bx) - \bz) \,\diff \bx.
\end{equation}
The Zwanzig projector allows us to define a coarse-grained process by applying it to the full system's generator~\cite{legollEffectiveDynamicsUsing2010a,zhang_effective_2016}.

\begin{definition}
    The \textbf{projected generator} $\lcg$ is defined by
    \begin{equation}
        \label{eq:def_cg_generator}
        \lcg = \cP \cL \cP.
    \end{equation}
\end{definition}
It can be shown that the abstract operator $\lcg$ is again the generator of a reversible SDE on CG space:
\begin{equation}
    \label{eq:reversible_cg_sde}
    \diff \BZ_t = \left[\frac{1}{\beta} \nabla \cdot \ba(\BZ_t) - \ba(\BZ_t)\nabla F(\BZ_t)\right]\diff t + \sqrt{2\beta^{-1}} \ba^{\nicefrac{1}{2}}(\BZ_t) \ts \diff \BB_t,
\end{equation}
which is driven by the free energy $F$ and the effective diffusion field
\begin{equation}
\label{eq:effective_diff}
\begin{split}
    \ba(\bz) &= \cP\left[\nabla \xi \BA \nabla \xi^\top \right](\bz) \\
    &= \mathbb{E}_\mu\big[\nabla\xi(\bx) \BA(\bx) \nabla\xi(\bx)^\top  \mid  \xi(\bx)=\bz\big].
    \end{split}
\end{equation}

Unless $\xi$ is linear, the CG dynamics will generally have a state-dependent diffusion field $\ba$, even if the full-space process is governed by the standard Langevin equation.  
\section{From Classical to Quantum: Witten Laplacian}
\label{sec:log_transform}

\subsection{General Definition}
We now revisit how the generator $\cL$ of a classical MD system such as~\eqref{eq:reversible_sde} can be transformed into a quantum-mechanical Hamiltonian.

\begin{definition}
    The \textbf{Witten Laplacian} of the generator $\cL$ is the Schrödinger operator
\begin{equation}
    \label{eq:log_transform}
    \cH = -\mu^{\nicefrac{1}{2}} \cL \mu^{-\nicefrac{1}{2}} = -e^{-\frac{\beta}{2} V} \cL e^{\frac{\beta}{2} V}.
\end{equation}
\end{definition}
    
A direct calculation shows that $\cH$ defined above is indeed of the same form as an electronic Hamiltonian. The proof can be found, for example, in Refs.~\onlinecite{pavliotis_stochastic_2014,klus_kernel-based_2020} and in Section \ref{SM:Proof1} of the supplementary material for the reader's convenience.
\begin{proposition}
\label{prop:conjugation} 
    The operator $\cH$ is a generalized Schrödinger operator
    \begin{equation*}
        \cH\phi = -\frac{1}{\beta}\nabla \cdot\left(\BA \nabla \phi \right) + V_q \phi,
    \end{equation*}
    with diffusion field $\BA$ and \textbf{conjugate quantum potential}
    \begin{equation}
    \label{eq:log_transform_quantum_potential}
        V_q = \frac{\beta}{4} \nabla V^\top \BA \nabla V - \frac{1}{2}\nabla \cdot (\BA \nabla V).
    \end{equation}
\end{proposition}

For standard Langevin dynamics, i.e., $\BA = \mathrm{Id}$, the term in front turns into the standard kinetic energy (Laplacian of $\phi)$, and the quantum potential simplifies to

\begin{equation}
V_q(x) = \frac{\beta}{4} \|\nabla V\|^2 - \frac{1}{2}\Delta V.
\label{eq:langevin_quantum_potential}
\end{equation}
For Langevin dynamics, the operator $\cH$ is therefore a standard Schrödinger operator. For position-dependent diffusion, however, it attains a generalized form. As $\cH$ is clearly Hermitian, we also find a relation to the Fokker--Planck generator:
\begin{equation*}
    \cH = \cH^\dagger = -\mu^{-\nicefrac{1}{2}}\cL^\dagger \mu^{\nicefrac{1}{2}}.
\end{equation*}

Turning to the spectral and time-evolution properties of $\cH$, let $\varphi_j$ be an eigenfunction of $\cL$ with eigenvalue $-\kappa_j$. Then
\begin{align*}
    \cH (\mu^{\nicefrac{1}{2}}\varphi_j) = - \mu^{\nicefrac{1}{2}} \cL \varphi_j = \kappa_j \ts \mu^{\nicefrac{1}{2}}\varphi_j,
\end{align*}
which shows that
\begin{equation*}
    \psi_j = \mu^{\nicefrac{1}{2}}\varphi_j
\end{equation*}
is an eigenfunction of $\cH$ with energy $E_j := \kappa_j \geq 0$. Thus, the energy spectrum of $\cH$ is precisely the spectrum of $-\cL$. In particular, the ground-state energy of $\cH$ is $E_0 = 0$ with eigenstate $\psi_0 = \exp(-\frac{\beta}{2} V)$, while excited states correspond to relaxation modes of the dynamics~\eqref{eq:reversible_sde}.

More generally, consider a solution $\phi(\bx, t)$ of the imaginary-time Schrödinger equation associated with $\cH$ since
\begin{equation}
\label{eq:imag_time_schroedinger}
    \pd{}{t} \phi(\bx, t) = -\cH \phi(\bx, t).
\end{equation}
Then $f(\bx, t) = \mu^{\nicefrac{1}{2}} \phi(\bx, t)$ solves the Fokker--Planck equation associated with the dynamics~\eqref{eq:reversible_sde}:
\begin{align*}
    \pd{}{t}f(\bx, t) &= \mu^{\nicefrac{1}{2}}(\bx) \pd{}{t}\phi(\bx, t) = -\mu^{\nicefrac{1}{2}}(\bx)\cH \phi(\bx, t) \\
     &= \cL^\dagger\bigl(\mu^{\nicefrac{1}{2}}(\bx)\phi(\bx,t)\bigr)
     = \cL^\dagger f(\bx,t).
\end{align*}
In summary, the Witten Laplacian is a Hamiltonian such that its energy spectrum is identical to the relaxation modes of $\cL$, while the associated imaginary-time dynamics allows us to track non-steady-state dynamics of the molecular system.

\subsection{Quantizing CG Dynamics}
The CG dynamics~\eqref{eq:reversible_cg_sde} is of exactly the same type as~\eqref{eq:reversible_sde}. The projected generator can thus be written as
\begin{equation*}
    \lcg \phi = \frac{1}{\beta}e^{\beta F}\nabla\cdot\left(e^{-\beta F} \ba \nabla \phi\right),
\end{equation*}
acting on functions $\phi \colon \R^k \to \R$ defined on the RC space. We can therefore proceed in exact analogy to the previous section and define the Hamiltonian as follows.

\begin{definition}
    The \textbf{coarse-grained Witten Laplacian} is the Schrödinger operator
    \begin{equation}
    \label{eq:cg_log_transform}
        \hcg = -\nu^{\nicefrac{1}{2}} \lcg \nu^{-\nicefrac{1}{2}} = -e^{-\frac{\beta}{2}F} \lcg e^{\frac{\beta}{2} F},
    \end{equation}
    which can be written explicitly as
    \begin{equation}
    \label{eq:cg_quantum_hamiltonian}
        \hcg \phi = -\frac{1}{\beta}\nabla \cdot\left(\ba \nabla \phi \right) +V_{\mathrm{cg}}\phi,
    \end{equation}
    where $\ba$ is the effective diffusion field~\eqref{eq:effective_diff} and 
$V_{\mathrm{cg}}$ is the \textbf{coarse-grained conjugate quantum potential}, given by
    \begin{equation}
\begin{split} 
V_{\mathrm{cg}}
&=
\frac{\beta}{4}
\nabla F^\top\mathbf a\nabla F
-
\frac12\nabla\cdot(\mathbf a\nabla F) 
\\
&=
\frac{\beta}{4}\nabla F^\top\mathbf a\nabla F
-
\frac12\mathbf a:\nabla^2F
-
\frac12(\nabla\cdot\mathbf a)\cdot\nabla F.
\end{split}
\label{eq:cg_quantum_potential}
\end{equation}
\end{definition}

Evaluating $V_{\mathrm{cg}}$ requires first and second derivatives of the free energy $F$ as well as first derivatives of the effective diffusion field $\ba$ through its divergence. The numerical construction therefore requires sufficiently smooth representations of both quantities, rather than estimates of their values alone. We describe their estimation in
Sec.~\ref{sec:algorithms}.

All statements about ground and excited states and imaginary-time propagation of the CG Hamiltonian $\hcg$ remain in place. We can therefore use quantum simulation methods to compute thermodynamic and kinetic properties of the CG dynamics~\eqref{eq:reversible_cg_sde}.

\section{Algorithms}
\label{sec:algorithms}
The main purpose of this study is to show that the Witten Laplacian is a viable tool for producing samples of the molecular equilibrium distribution, which can be processed by kinetic learning methods such as \emph{generator extended dynamic mode decomposition} (gEDMD). There are many possible ways these ideas can be exploited. The procedure we investigate in this study is focused on analyzing kinetics of CG models, and involves the following steps:
\begin{enumerate}
    \item Obtain an estimate of the free energy $F$ and effective diffusion $\ba$.
    \item Simulate imaginary-time dynamics associated with $\hcg$ to obtain a (large) sample of the ground-state wave function $\psi_0 = \exp(-\frac{\beta}{2} F)$.
    \item Use gEDMD on the DMC samples to estimate transition rates and timescales associated with $\lcg$.
\end{enumerate}
 We describe these steps in detail in the following sections and provide a more complete summary in Algorithm~\ref{alg:cg_dmc_gedmd}.

% Irrespective of the method employed,  can be used to correct for instance for samples generated by high-temperature simulations or other biased sampling methods.

\subsection{Learning the Free Energy}\label{sec:algorithmsFreeEnergy}
Estimation of the free energy is long-standing research topic with many well-developed algorithms~\cite{lelievre_free_2010}. As an example, \emph{force matching}~\cite{noidMultiscaleCoarsegrainingMethod2008a} takes samples $\bx_l$ in full space, and minimizes the loss
\begin{equation*}
    F = \argmin_{\tilde{F}(\bz)} \frac{1}{m} \sum_{l=1}^m w_l \|-\nabla_\bz \tilde{F}(\xi(\bx_l)) - \bbf_{\mathrm{loc}}(\bx_l)\|^2,
\end{equation*}
where the statistical weights $w_l \geq 0$ correct for differences between the sampling distribution and the target equilibrium distribution $\mu$, and $\bbf_{\mathrm{loc}}$ is the local mean force derived from a force mapping operator $\BM$:
\begin{align*}
    \bbf_{\mathrm{loc}}(\bx) &=  -\nabla_\bx V \cdot \BM + \nabla_x \cdot \BM.
\end{align*}
A typical choice of mapping operator is $\BM = \nabla_\bx \xi [(\nabla_\bx \xi)^\top\nabla_\bx \xi] ^{-1}$, but other choices can be statistically advantageous~\cite{kramer_statistically_2023}.
% Metadynamics, on the other hand, produces samples whose distribution is approximately uniform in $\bz$. After running the simulation long enough, the free energy can be recovered by taking the difference between the current energy level $E(t)$ and the accumulated bias:
% \begin{equation*}
%     F(\bz) = E(t) - V_{\mathrm{bias}}(\bz).
% \end{equation*}
If only equilibrium samples, but no forces, are available, we instead estimate the free energy using \emph{score matching}~\cite{ScoreMatching2005} (SM), which determines the parameters $\theta$ of the free energy model $F_\theta$ by minimizing
\begin{equation}
\mathcal{L}_{\mathrm{SM}}(\theta)
=
\mathbb{E}_{\bz \sim \nu}
\left[
\frac{1}{2}\left\|\nabla_\bz F_\theta(\bz)\right\|^2
-
\frac{1}{\beta}\Delta_\bz F_\theta(\bz)
\right].
\label{eq:ScoreMatching}
\end{equation}

While force and score matching provide computationally inexpensive estimates of a free energy model, it has been observed that if transition regions between metastable basins are poorly sampled, both methods tend to reproduce the local free-energy gradients well, but may incorrectly characterize the
relative basin populations\cite{JEWSON2022}.
To improve the quality of the resulting model, we fine-tune the
parameters $\theta$ of the free-energy model $F_\theta$ by minimizing
the \emph{relative entropy}
\begin{equation}
\mathcal{L}_{\mathrm{RE}}(\theta)
=
D_{\mathrm{KL}}(\nu\|p_\theta)
=
\mathbb{E}_{\bz\sim \nu}\left[
     \log\frac{\nu(\bz)}{p_\theta(\bz)}
\right],
\label{eq:RelativeEntropy}
\end{equation}
where $D_{\mathrm{KL}}$ denotes the Kullback--Leibler divergence,
$\nu$ is the equilibrium density of the projected MD configurations,
and $p_\theta(\bz)$ is the
Boltzmann density associated with $F_\theta$. This refinement has been shown to correct
modeling errors in an alanine dipeptide potential trained by force
matching~\cite{THALER2022}.

Since evaluating the quantum potential (\ref{eq:cg_quantum_potential}) requires first and second
derivatives of the learned free energy, we require a sufficiently smooth representation. For force matching and score matching, we represent $F_\theta$ using neural networks with smooth activation functions, while for free-energy surfaces obtained via metadynamics, we use a periodic Fourier expansion, so that both representations provide the derivatives needed to construct the quantum potential.

\subsection{Learning the Effective Diffusion}\label{sec:algorithmsDiffusion}

The effective diffusion can be estimated by a method that is similar to force matching, called \emph{diffusion matching}\cite{Vahid2025}. We first define the local diffusion tensor as
\begin{equation*}
    \ba_{\mathrm{loc}}(\bx)
    =
    \nabla_\bx \xi(\bx)
    \BA(\bx)
    \nabla_\bx \xi(\bx)^\top,
\end{equation*}
see~\eqref{eq:effective_diff}. The effective diffusion field is then estimated by minimizing
\begin{equation}
\label{eq:diffusion_matching}
    \ba = \argmin_{\tilde{\ba}\in \mathcal A} \frac{1}{m} \sum_{l=1}^m w_l \|\tilde{\ba}(\xi(\bx_l)) - \ba_{\mathrm{loc}}(\bx_l)\|_F^2,
\end{equation}
where $\|\cdot\|_{\mathrm F}$ denotes the Frobenius norm and $\mathcal{A}$ the chosen class of diffusion models. As in force matching, the weights \(w_{l}\) can be used to correct for any difference between the sampling and the target equilibrium distributions.
 
To evaluate the quantum potential \eqref{eq:cg_quantum_potential}, we require a differentiable representation of the
diffusion field. For low-dimensional angular coordinates,
we represent its components by finite trigonometric
expansions, whose coefficients are determined by weighted
least squares. For higher-dimensional coarse coordinates, we use the
restricted but more expressive model
\begin{equation}
\label{eq:scalar-diffusion}
    {\ba}_s(\bz)=s_\theta(\bz)\ba_0,
\end{equation}
where $s_\theta$ is a differentiable scalar function.
This reduces the fitting problem to a single scalar function $s_\theta$, thus avoiding the task of identifying all of the components of a high-dimensional diffusion tensor. The specific representations and fitting parameters are given below for each example. 

As a baseline for comparison, we will often also consider the following constant diffusion tensor
\begin{equation}
\label{eq:constant-diffusion}
   \ba_0 =  \frac{1}{m} \sum_{l=1}^{m}  \,\ba_{\mathrm{loc}}(\bx_l),
\end{equation}
which minimizes the loss \eqref{eq:diffusion_matching} over constant matrices. This baseline retains the average magnitude and anisotropy of the local diffusion while removing its spatial variation.

\subsection{Diffusion Monte Carlo Simulations}\label{sec:algorithmsDMC}
\emph{Diffusion Monte Carlo (DMC)}~\cite{QMC2001,Austin2012,ASSARAF2000} is a powerful simulation-based method for computing the ground-state energy $E_0$ associated with a Hamiltonian $\cH$ based on imaginary-time propagation. In our setting, we use DMC to generate a time-dependent ensemble of samples (walkers) from the solution $\phi(\bz, t)$ of \eqref{eq:imag_time_schroedinger} for the coarse-grained Hamiltonian:
\begin{equation*}
    \pd{}{t}\phi(\bz, t) = -\hcg \phi(\bz, t).
\end{equation*}
The main steps are presented in Algorithm~\ref{alg_dmc}. Each iteration consists of a diffusion step based on the diffusive (second order) part of the Hamiltonian, i.e.,
\begin{equation*}
    \frac{1}{\beta}\nabla \cdot\left(\ba \nabla \phi \right) = \frac{1}{\beta} \ba : \nabla^2 \phi + \frac{1}{\beta} (\nabla \cdot \ba) \cdot \nabla \phi.
\end{equation*}
Note that, unlike a standard DMC implementation, this corresponds not just to a plain Brownian evolution but a full drift-diffusion process with drift field $\nabla \cdot \ba$ and diffusion field $\ba$ (while it reduces to standard Brownian motion if $\ba$ is a constant multiple of the identity). The diffusion step is followed by a weighting and fixed-population resampling step based on the quantum potential $V_{\mathrm{cg}}$. Finally, the energy is calculated using
\begin{equation}
\label{eq:dmc_energy}
    E(t) = \frac{\innerprod{\hcg \phi_0}{\phi_t}}{\innerprod{\phi_0}{\phi_t}},
\end{equation}
where $\phi_t = \phi(\cdot, t)$. If the initial state $\phi_0$ has nonzero overlap with the ground state $\psi_0$, then $\phi_t$ converges to a multiple of $\psi_0$ as the imaginary-time propagation damps the excited-state contributions. Consequently, the energy converges to the ground-state value
\begin{equation}
    \lim_{t \rightarrow \infty} E(t) = E_0 = 0,
\end{equation}
and the walkers sample the ground-state wave function
\begin{equation*}
    \psi_0(\bz) \propto \exp\big(-\tfrac{\beta}{2}F(\bz)\big).
\end{equation*}
Since the ground-state energy $E_0$ is known and uninformative, our main interest is to obtain the collection of samples which can then be used for downstream processing. 

\begin{algorithm}
\caption{Fixed-Population Diffusion Monte Carlo with State-Dependent Diffusion \label{alg_dmc}}
{\raggedright
\noindent
\begin{tabular}{@{}ll@{}}
    \textbf{Input:} & initial distribution $\phi_0$,\\
    & initial reference energy $E_r$,\\
    & number of walkers $N$,\\
    & time step $\Delta_t$,\\
    & number of iterations $n_{\mathrm{iter}}$
\end{tabular}\par
}
\begin{algorithmic}[1]
\State Initialize $N$ walkers at $\bz^{(j)}_0, \, 1 \leq j \leq N$, sampled from $\phi_0$.
\For{i = 1, \ldots, $n_{\mathrm{iter}}$}
    \State Draw $\boldsymbol{\eta}^{(j)}_i\sim\mathcal N(0,I)$.
    \State Random walk step: 
    \[ \bz^{(j)}_{i} = \bz^{(j)}_{i-1} + \frac{1}{\beta}(\nabla \cdot \ba)(\bz^{(j)}_{i-1}) \Delta_t + \sqrt{2\Delta_t\beta^{-1}} \ba^{\nicefrac{1}{2}}(\bz^{(j)}_{i-1}) \boldsymbol{\eta}_i^{(j)}. \]
    \State Update the reference energy:
\[
E_r = \frac{1}{N}\sum_{j=1}^{N}V_{\mathrm{cg}}(\bz_i^{(j)}).
\]
    \State Branching step: 
    \[ P^{(j)} = \exp\left( -\frac{1}{2}\Delta_t(V_{\mathrm{cg}}(\bz^{(j)}_{i}) + V_{\mathrm{cg}}(\bz^{(j)}_{i-1}) - 2E_r)\right).\]
    \State Normalize the branching weights:
    \[ p^{(j)} = \frac{P^{(j)}}{\sum_{k=1}^{N}P^{(k)}}. \]
    \State Systematically resample $N$ walkers according to the probabilities $p^{(j)}$.
\EndFor
\State Evaluate ground-state energy.
\end{algorithmic}
\end{algorithm}

In addition to the standard DMC procedure outlined above, we also consider an importance-sampled formulation.
Given a positive trial wave function $\psi_T$, this
approach propagates instead the mixed distribution
$f(\bz,t)=\psi_T(\bz)\phi(\bz,t)$.
The corresponding walker dynamics retain the same
diffusion tensor but acquire an additional drift, given by
\begin{equation}
\mathbf b_T
=
\frac{1}{\beta}\nabla\cdot\ba
+
\frac{2}{\beta}\ba\nabla\log\psi_T,
\end{equation}
while the branching weights are computed using the
local energy $E_L=\hcg\psi_T/\psi_T$ in place of
$V_{\mathrm{cg}}$. To reduce the time-step error of this move, each proposed step
$\bz \to \bz'$ is accepted with the Metropolis--Hastings
probability~\cite{REYNOLDS1982,UMRIGAR1993}
\begin{equation}
\label{eq:dmc_acceptance}
A = \min\left\{1,\,
\frac{\psi_T^2(\bz')\, q(\bz \mid \bz')}{\psi_T^2(\bz)\, q(\bz' \mid \bz)}\right\},
\end{equation}
where $q$ is the Gaussian transition density of the move.
 In the long-time limit, the walker distribution
converges to $f_\infty(\bz)\propto
\psi_T(\bz)\psi_0(\bz)$. Since the subsequent kinetic analysis
requires expectations with respect to the CG equilibrium
distribution  $\nu(\bz)\propto\psi_0^2(\bz)$,
the DMC samples are assigned reweighting factors
\begin{equation}
\label{eq:dmc_reweighting}
w_l \propto
\frac{\nu(\bz_l)}{f_\infty(\bz_l)}
\propto
\frac{\psi_0(\bz_l)}{\psi_T(\bz_l)}.
\end{equation}
For standard DMC, corresponding to $\psi_T=1$,
these reduce to
$w_l\propto\exp(-\beta F(\bz_l)/2)$.
In particular, choosing $\psi_T=\psi_0$ yields samples
from the equilibrium distribution
$\nu(\bz)\propto\psi_0^2(\bz)$,
without requiring additional reweighting.

\subsection{Learning Kinetics: Generator EDMD}\label{sec:algorithmsGEDMD}
The final step is to approximate the CG generator $\lcg$ in order to extract its eigenmodes and eigenfunctions, which encode slow transition rates and timescales for the CG dynamics~\eqref{eq:reversible_cg_sde}. The eigenvalue equation to solve is thus
\begin{equation*}
    \lcg \eta_j = -\omega_j \eta_j.
\end{equation*}
If the CG map $\xi$ is chosen well, these eigenmodes can be expected to provide good approximations to the solutions of~\eqref{eq:eigenmodes_full_gen}. To approximate $(\omega_j, \eta_j)$, we require two inputs: the first is a finite-dimensional basis set $\Psi \colon \R^k \to \R^n$, which serves to construct a matrix approximation of $\lcg$. In addition, we need samples in the CG space $\bz_1, \dots, \bz_m$, which serve as training data. Following the generator EDMD method~\cite{klus_data-driven_2020}, we compute the empirical mass and stiffness matrices
\begin{align}
\label{eq:gen_mass_stiffness}
    \BC &= \frac{1}{m}\sum_{l=1}^m w_l \Psi(\bz_l)\otimes \Psi(\bz_l), &\\ \BB &= \frac{1}{m\beta} \sum_{l=1}^m w_l \nabla \Psi(\bz_l) \ba(\bz_l) \nabla \Psi(\bz_l)^\top.
\end{align}
Here, $\Psi(\bz)$ is an $n$-dimensional vector comprising all basis functions evaluated at $\bz$, and $w_l$ are again non-negative weights to correct for deviations from the CG equilibrium distribution. In our setting, the samples $\bz_l$ are generated by DMC, and the weights are chosen according to~\eqref{eq:dmc_reweighting} to account for the difference between the DMC sampling distribution and the CG equilibrium distribution $\nu$. From these matrices, a finite-dimensional approximation of the eigenvalue problem for $\lcg$ is obtained as
\begin{equation*}
    \BB \bv_j = \hat{\omega}_j \BC \bv_j,
\end{equation*}
where the eigenfunctions are encoded by the eigenvectors as linear combinations of the basis set:
\begin{equation*}
    \hat{\eta}_j(\bz) = \Psi(\bz)^\top \bv_j.
\end{equation*}

\begin{algorithm}
\caption{Kinetic analysis of CG dynamics using DMC}
\label{alg:cg_dmc_gedmd}
\begin{algorithmic}[1]
\Statex \textbf{Input:} Microscopic training data, CG map $\xi$,
inverse temperature $\beta$, basis $\Psi$, and DMC parameters.

\State Estimate a smooth free energy $F$, e.g., using force
matching or score matching (Sec.~\ref{sec:algorithmsFreeEnergy}).

\State Estimate the effective diffusion tensor $\ba$
using diffusion matching
(Sec.~\ref{sec:algorithmsDiffusion}).

\State Construct the coarse-grained Hamiltonian $\hcg$
from $F$ and $\ba$ using~\eqref{eq:cg_quantum_hamiltonian}
and~\eqref{eq:cg_quantum_potential}.

\State Generate samples $\{\bz_l\}_{l=1}^{m}$
using standard DMC (Algorithm~\ref{alg_dmc})
or its importance-sampled variant with
trial wave function $\psi_T$.

% \State Assign equilibrium reweighting factors
% \[
% w_l=\frac{\psi_0(\bz_l)}{\psi_T(\bz_l)}.
% \]
% For standard DMC, $w_l=e^{-\beta F(\bz_l)/2}$;
% for $\psi_T=\psi_0$, $w_l=1$.
\State Assemble the gEDMD mass and stiffness matrices
$\BC$ and $\BB$ using \eqref{eq:gen_mass_stiffness} and equilibrium reweighting factors
$w_l$ defined in \eqref{eq:dmc_reweighting}.

\State Solve the generalized eigenvalue problem
\[
\BB\bv_j=\hat{\omega}_j\BC\bv_j.
\]

\State Recover the approximate generator eigenfunctions
and relaxation timescales:
\[
\hat{\eta}_j(\bz)=\Psi(\bz)^\top\bv_j,
\qquad
\hat{t}_j=\frac{1}{\hat{\omega}_j},
\quad \hat{\omega}_j>0.
\]

\Statex \textbf{Output:} Estimated relaxation rates
$\hat{\omega}_j$, timescales $\hat{t}_j$, and
eigenfunctions $\hat{\eta}_j$.
\end{algorithmic}
\end{algorithm}

\section{Results}
\label{sec:results} 

We evaluate the proposed framework on five distinct systems of increasing complexity: a one-dimensional double well potential, a two-dimensional lemon-slice potential, a coarse-grained representation of a modified lemon-slice potential, the alanine dipeptide and the deca-alanine peptide. The first two are simple enough to be tractable with analytical tools and are validated against finite element methods (FEM). The third one highlights the changes to the algorithm that are due to the coarse-graining procedure, while the final two examples demand a more careful numerical treatment and better reflect the challenges encountered in realistic molecular systems.

For simplicity, throughout this section we write $\lambda_j$ for the generator eigenvalues and $t_j=1/\lambda_j$ for the corresponding relaxation timescales, without distinguishing
between full- and coarse-grained dynamics. Depending on the system, $\lambda_j$ thus stands for $\kappa_j$ in~\eqref{eq:eigenmodes_full_gen}, or for $\omega_j$
and its estimate $\hat{\omega}_j$ from Sec.~\ref{sec:algorithmsGEDMD}.

\subsection{Two Model Systems}\label{sec:ModelSystems}
As a first illustration, we consider a one-dimensional model governed by Langevin dynamics~\eqref{eq:langevin_sde}, without applying any coarse graining. In this case, we can evaluate the quantum potential $V_q$ analytically, and in this way validate the DMC and kinetic learning aspects of the method.

More precisely, we consider a one-dimensional double-well potential
\begin{equation*}
    V(x) = K(x^2 - 1)^2,
\end{equation*}
with parameter $K$ fixed to $2.5$. The conjugate quantum potential then becomes
\begin{equation}
\label{eq:qm_potential_dw}
\begin{split}    
V_q(x) &= \frac{\beta}{4}V'(x)^2 - \frac{1}{2}V''(x) \\  
&= 4\beta K^2 x^2 (x^2 - 1)^2 - 2K(3x^2 - 1).
\end{split}
\end{equation}

It should be noted that, for $\beta > 3/(2K)$, the quantum potential exhibits an additional local minimum at $x=0$, exactly at the location of the barrier of the classical potential. This is in fact expected: the quantum potential can be shown to possess additional local minima at all critical points of $V$. Despite this, the walkers asymptotically sample the bimodal ground-state wave function $\psi_0 \propto \exp(-\beta V/2)$, as discussed in Sec.~\ref{sec:algorithmsDMC}.

\begin{figure} 
\includegraphics[width=1\linewidth]{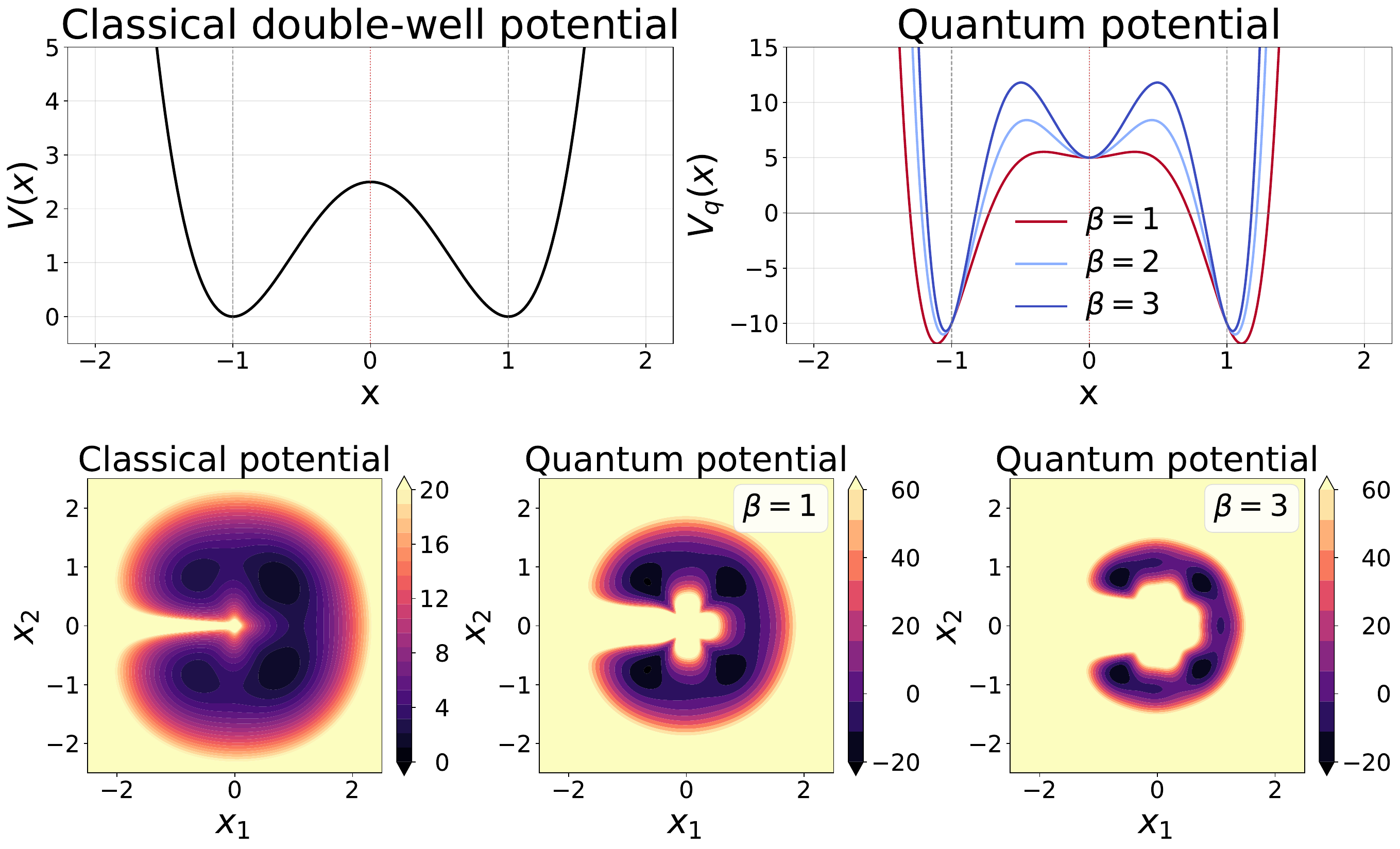}
    \caption{\textbf{Classical and quantum potentials for the double-well and lemon-slice systems.} The top row shows the classical double-well potential $V(x)=K(x^2-1)^2$ with $K=2.5$ (left) and its quantum counterpart for inverse temperatures $\beta=1,2,3$ (right). The bottom row shows the classical two-dimensional lemon-slice potential $V(x_1,x_2)$ (left) and its quantum counterparts at $\beta=1$ (middle) and $\beta=3$ (right), illustrating the temperature dependence of the quantum potentials.}
    % \magenta{Code is available in \texttt{Paper/ModelSystems.ipynb}}.}
    \label{fig:ModelSystems}
\end{figure}

% \begin{equation}
% \label{eq:qm_potential_dw}
%     V_q(\bx) = \frac{\beta}{4}V'(\bx)^2 - \frac{1}{2}V''(\bx) = 4\beta K^2 \bx^2 (\bx^2 - 1)^2 - 2K(3\bx^2 - 1).
% \end{equation}
The top row of Fig.~\ref{fig:ModelSystems} shows both the classical and quantum potentials for multiple inverse temperatures, illustrating how the quantum potential minima shift as the temperature is altered. 

 % \begin{figure}
 %     \centering
 %     \includegraphics[width=1\linewidth]{pics_LT/DoubleWellComparison.png}
 %     \caption{\textbf{Classical and quantum double-well potentials.} The left panel shows the classical double-well potential $V(x) = K(x^2 - 1)^2$, with $K=2.5$. The right panel shows the corresponding quantum potential $V_{\mathrm q}(x)$ for three different inverse temperatures $\beta$, illustrating its dependence on temperature. \magenta{Code is available in \texttt{Paper/DoubleWell.ipynb}}}
 %     \label{fig:double_well_comparison}
 % \end{figure}

\begin{figure} 
    \centering
    \includegraphics[width=1\linewidth]{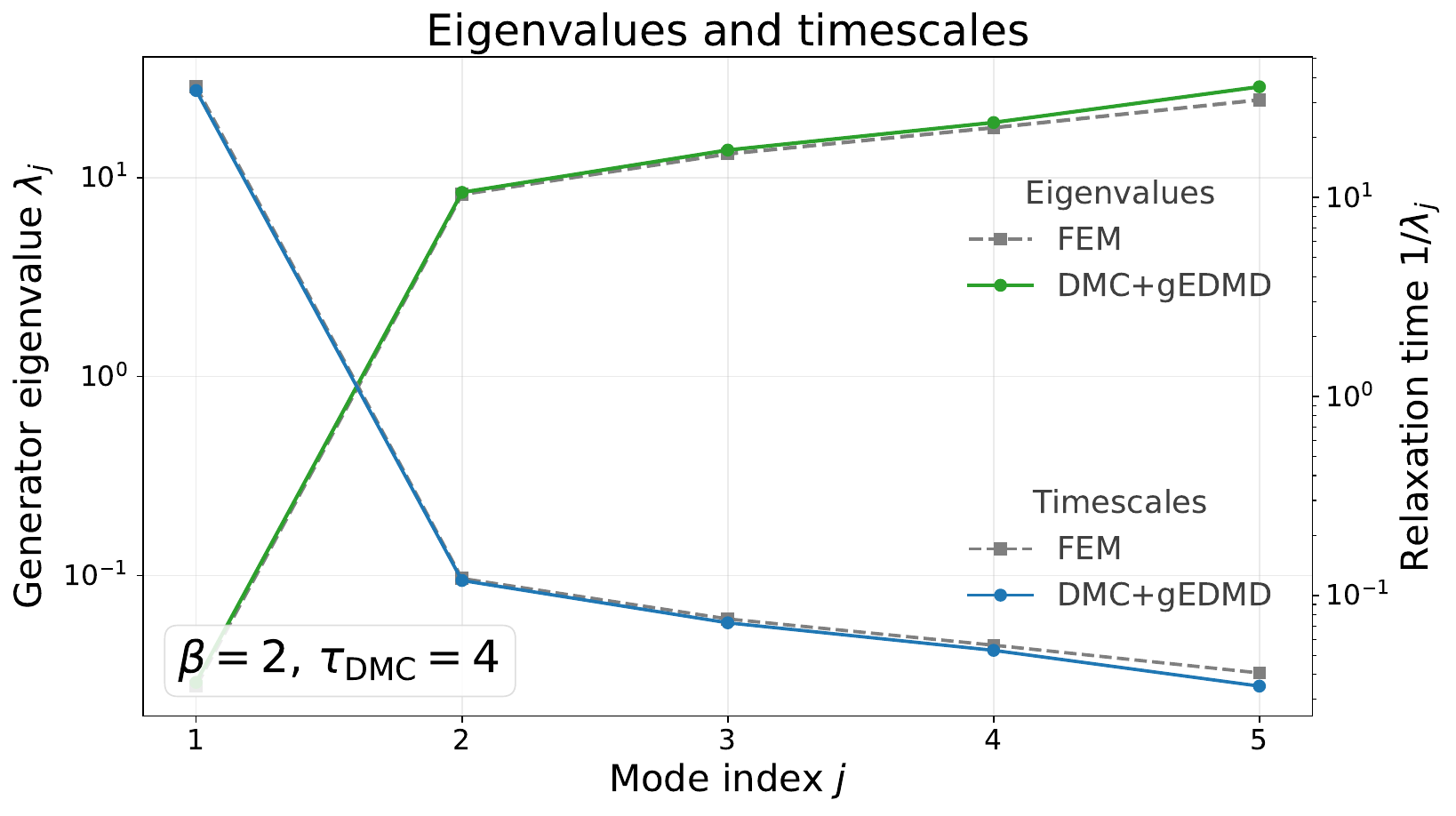}
    \caption{\textbf{Double-well relaxation spectrum}. Comparison of the leading generator eigenvalues and associated relaxation timescales for the one-dimensional double-well system. The finite-element discretization provides the reference spectrum, while the DMC+gEDMD estimate uses walkers that are reweighted back to the Boltzmann ensemble. See Table~\ref{tab:DMCDoubleWellParameters} for more information about the experiment. 
    }
    \label{fig:eigenvaluesComparison}
\end{figure}

 To validate the proposed DMC–gEDMD pipeline, we compute reference eigenvalues using a finite-element discretization of the generator and compare them with the eigenvalues obtained from our method, with $10^4$ walkers uniformly sampled from $[-2.2, 2.2]$ and evolved for $\tau_{\mathrm{DMC}}= 4$ simulation time. As can be seen in Fig.~\ref{fig:eigenvaluesComparison}, the estimates reproduce both the leading FEM eigenvalues and the corresponding relaxation timescales with high accuracy.

\begin{figure}
    \centering
    \includegraphics[width=1\linewidth]{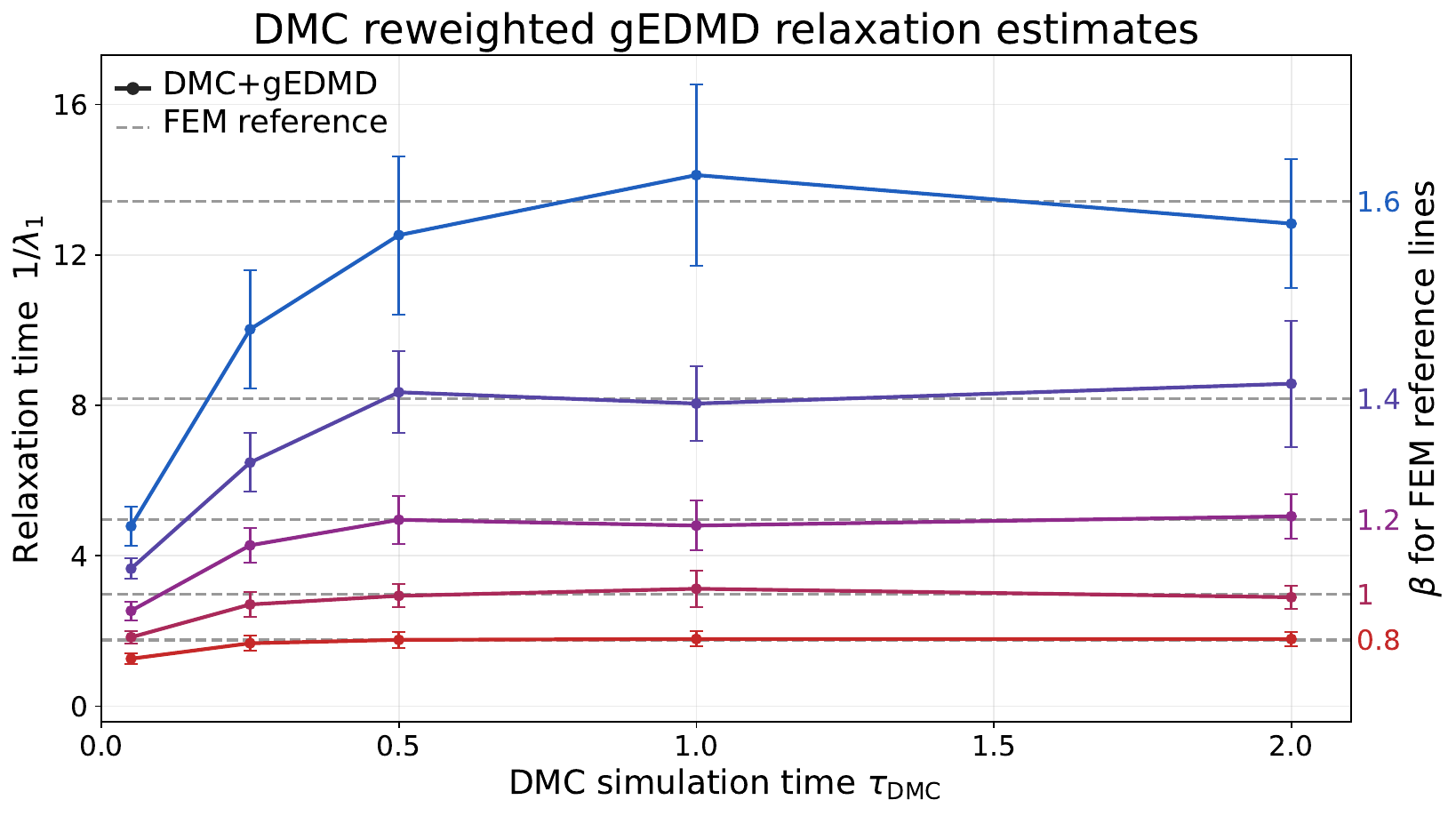}
    \caption{\textbf{Convergence of DMC-reweighted gEDMD relaxation-time estimates for the double well system.} Estimated slow relaxation times $1/{\lambda_1}$ are shown as functions of the DMC simulation time $\tau_{\mathrm{DMC}}$ for several inverse temperatures $\beta$. For each pair $(\beta,\tau_{\mathrm{DMC}})$, the markers indicate the mean over independent repetitions, while the error bars show one sample standard deviation across runs. The gEDMD matrices are built using importance-reweighting so that the final DMC walker population approximates expectations with respect to the target equilibrium distribution. Dashed horizontal lines denote the corresponding finite-element reference values, with the associated $\beta$ values indicated on the right-hand axis. See Table \ref{tab:DMCDoubleWellParameters} for more information about the experiment.}
    \label{fig:DMC-Convergence}
\end{figure}

As the reference spectrum was shown to be well approximated, our next investigation concerns how the accuracy of the slowest relaxation timescales depends on the duration of the DMC propagation. Figure~\ref{fig:DMC-Convergence} compares these estimates with the FEM reference for several inverse temperatures. For all studied values of $\beta$, the estimates converge to the reference values despite the short DMC propagation times.

% we initialize all the walker uniformly on $[-1.01, -0.99]$, which consists of a narrow interval around the left potential minimum. For all studied values of $\beta$, one sees a clear convergence to the reference values, despite the short DMC time used. 

We now consider the two-dimensional lemon-slice potential defined in Ref.~\onlinecite{nuske_spectral_2021}, which, in polar coordinates, is given by
\begin{equation}
V(r,\varphi) = \cos(4\varphi)\;+\;\sec\!\Big(\frac{\varphi}{2}\Big)\;+\;10\,(r-1)^2\;+\;\frac{1}{r}.
    \label{eq:lemon_slice}
\end{equation}
Its quantum counterpart can be computed analytically and its explicit expression and derivation are provided
in Sec.~\ref{sec:QuantumLemonSlice} of the supplementary material.

\begin{figure}
    \centering
    \includegraphics[width=1\linewidth]{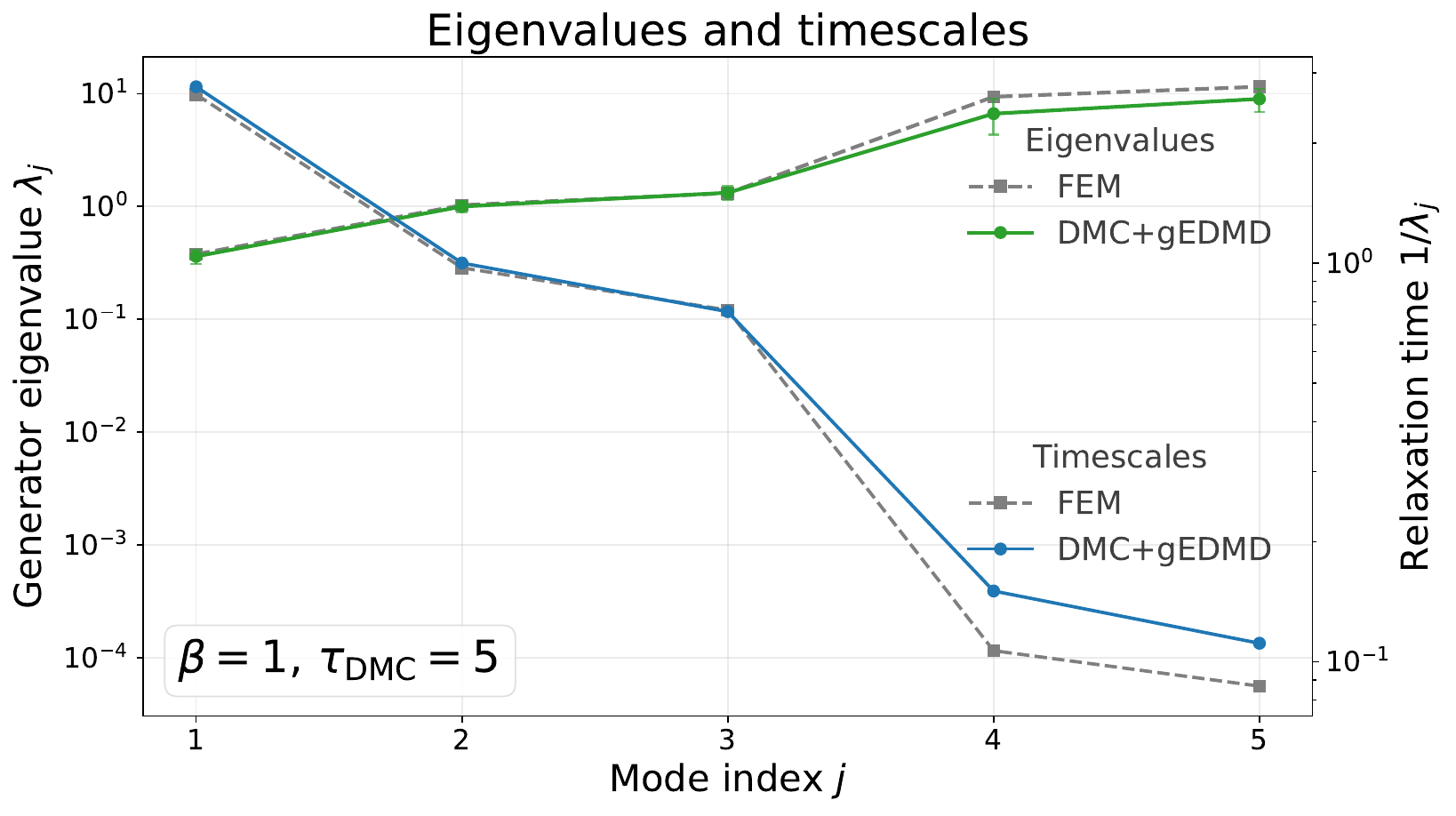}
    \caption{\textbf{Lemon-slice relaxation spectrum}. Comparison of the leading generator eigenvalues and associated relaxation timescales for the two-dimensional lemon-slice system. See Table~\ref{tab:DMCReweightedGEDMDLemonSliceParameters}
 for more information.}
    \label{fig:LemonSlice-Eigenvalues&Timescales}
\end{figure}

As in the double-well example, the resulting quantum potential has a temperature-dependent nature, as shown in the bottom row of Fig.~\ref{fig:ModelSystems}. We compare the DMC-gEDMD results for a single fixed inverse temperature $\beta=1$ to that obtained using a finite element method. Again, a good agreement is observed in Fig.~\ref{fig:LemonSlice-Eigenvalues&Timescales}, particularly so among the first three nontrivial modes which encode transitions between the four potential wells.
 
\begin{figure}
    \centering
    \includegraphics[width=1\linewidth]{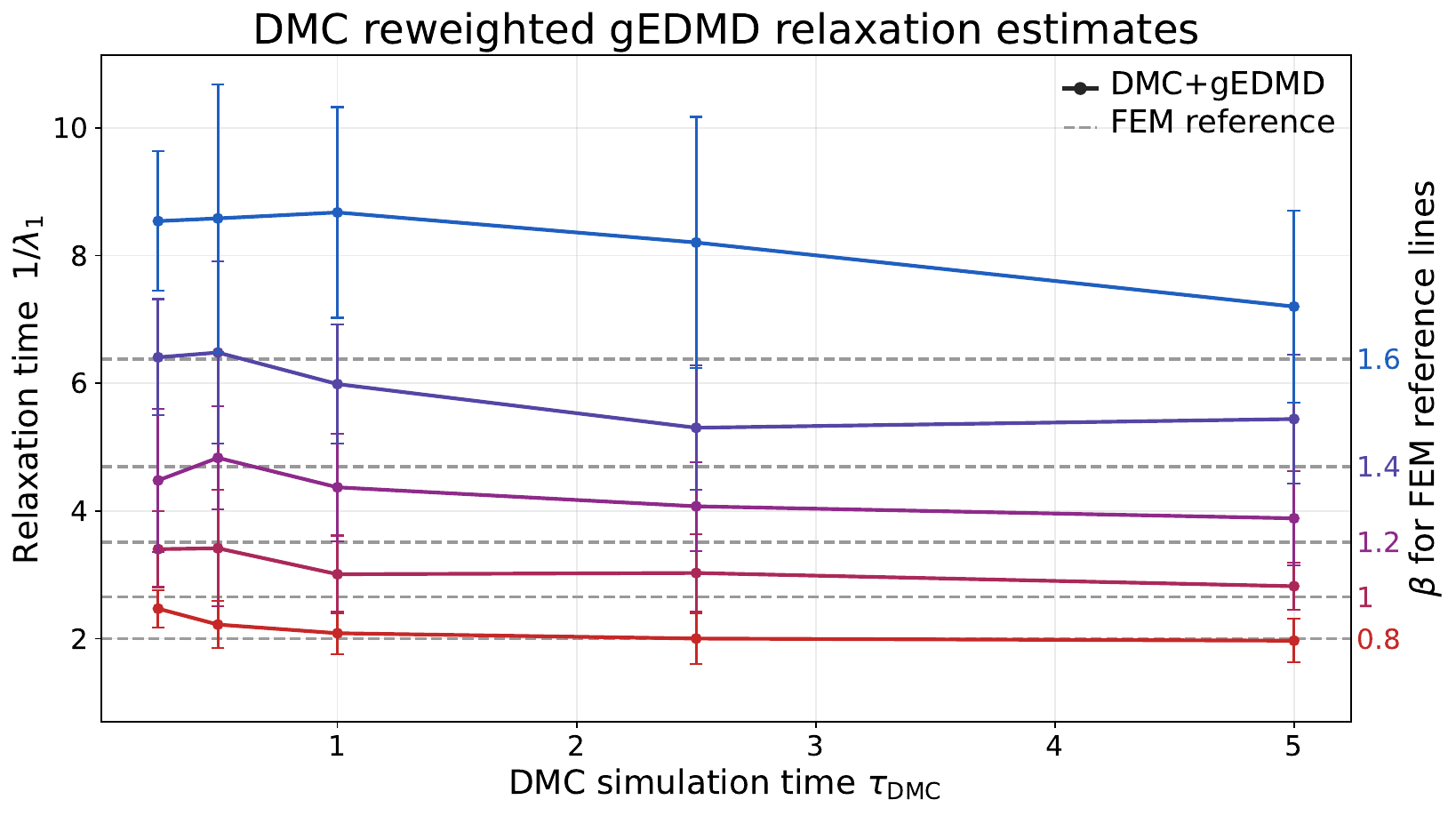}
    \caption{\textbf{Convergence of DMC-reweighted gEDMD relaxation-time estimates for the lemon-slice system.}
Estimated slow relaxation times $1/\lambda_1$ are shown as functions of the DMC simulation time $\tau_{\mathrm{DMC}}$ for several inverse temperatures $\beta$. See Table \ref{tab:DMCReweightedGEDMDLemonSliceParameters} for more information. 
% \magenta{Code is available in \texttt{PaperCode/ModelSystems/LemonSlice/figures}}
}
    \label{fig:LemonSliceConvergence}
\end{figure}

We also study the convergence of the slowest relaxation time with respect to the DMC propagation time in Fig.~\ref{fig:LemonSliceConvergence}, indicating similar results as for the one-dimensional case.

Fig.~\ref{fig:LemonSliceConvergence} illustrates how the rate estimation problem becomes harder for a fixed
DMC propagation time as the inverse temperature increases. As the slowest FEM relaxation time grows from
$2.00$ at $\beta=0.8$ to $6.38$ at $\beta=1.6$, a fixed DMC propagation time covers a smaller fraction
of the slow relaxation timescale, so the reweighted walker population does not perfectly reflect the desired Boltzmann
equilibrium. This incomplete convergence contributes to overestimating the
slowest relaxation time and explains the somewhat decreased accuracy depicted in the figure.

\subsection{Coarse-Grained Model System}
 
\begin{figure} 
    \centering
    \includegraphics[width=1\linewidth]{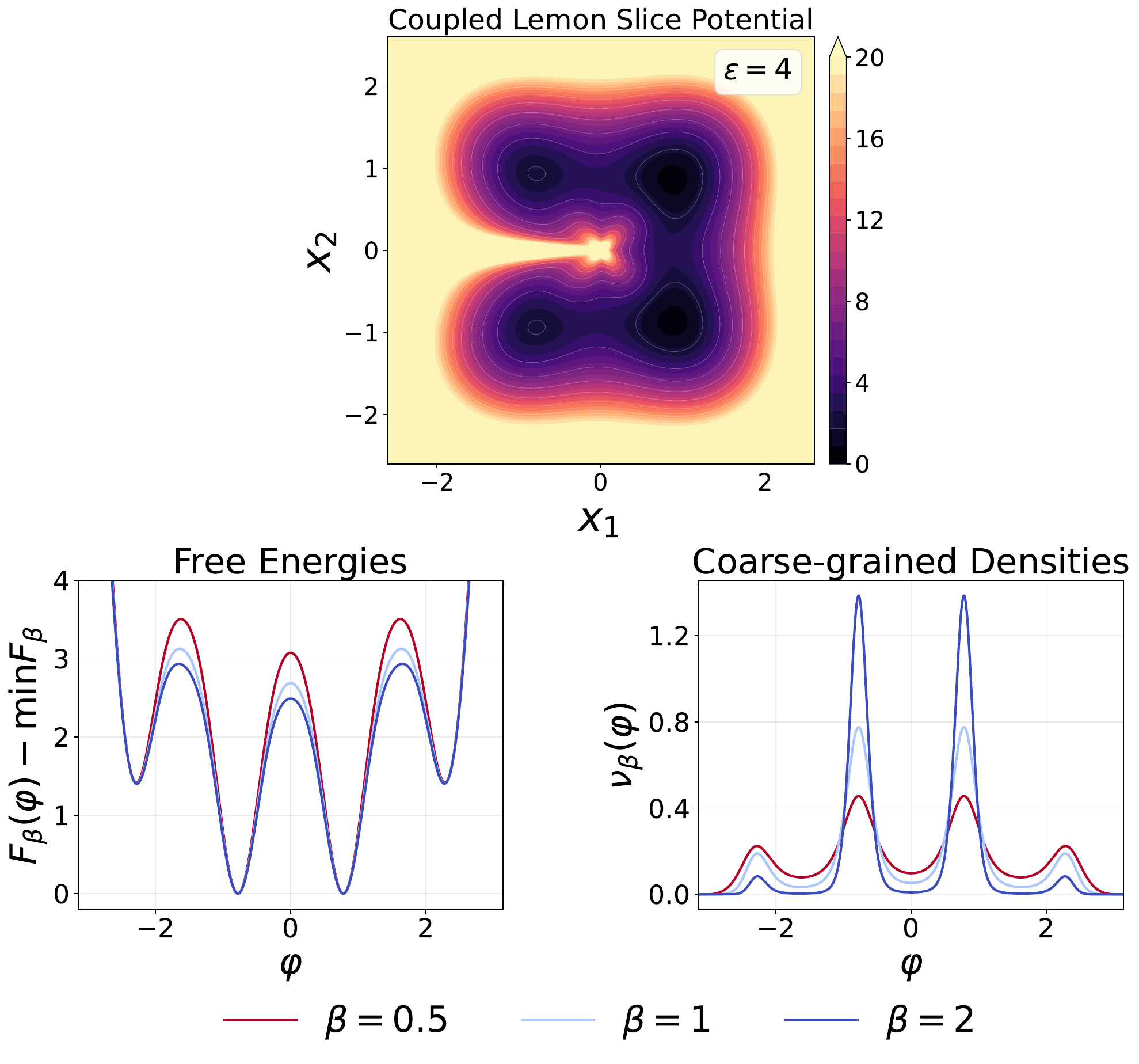}
    \caption{ \textbf{Angular coarse graining of the coupled lemon-slice potential.} The upper panel shows the modified two-dimensional lemon-slice potential $V_\varepsilon(x_1,x_2)$ for $\varepsilon = 4$. The lower panels show the corresponding angular free energies $F_\beta(\varphi)$, shifted so that their minima are zero, for several inverse temperatures $\beta$ (left), and the associated normalized coarse-grained densities $\nu_\beta(\varphi)\propto e^{-\beta F_\beta(\varphi)}$ (right). %\magenta{See \texttt{PaperCode/CoupledLemonSlice/} for the code}
    }
    \label{fig:CoupledLemonSlice}
\end{figure}

Next, we study a minimal model for a coarse-grained representation. To this end, we consider a modified version of the lemon-slice potential~\eqref{eq:lemon_slice}, given by
\begin{equation}
    V_\varepsilon(r,\varphi)
= V(r, \varphi)
+ \varepsilon(r-1)\cos(4\varphi),
\end{equation}
and project it onto the one-dimensional CG coordinate $\xi(r, \varphi) = \varphi$, i.e., the angular coordinate. The coupling is added to ensure that the free energy induced by the CG map $\xi$ acquires a nontrivial dependence on $\beta$, which would reduce to just an additive shift for $\varepsilon = 0$. The temperature dependence is shown in Fig.~\ref{fig:CoupledLemonSlice} and reflects the potential for the coupling parameter $\varepsilon = 4$.  
 
\begin{figure} 
    \centering
\includegraphics[width=1\linewidth]{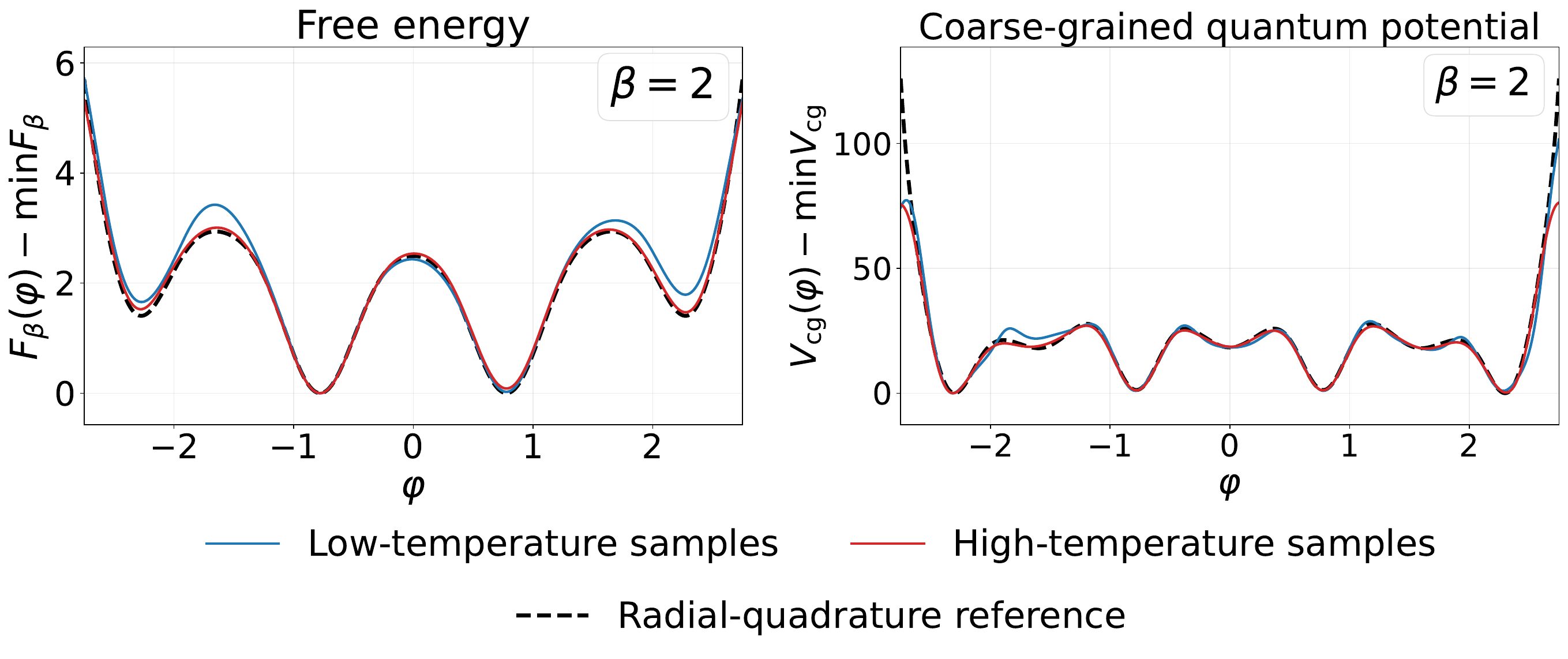}
\caption{\textbf{Free-energy identification and corresponding quantum potential.}
The left panel compares the low-temperature angular free energy
\(F_{\beta}(\varphi)\), shifted so that its minimum is zero, with the two neural network-based force-matching approaches: one trained directly on
low-temperature samples ($\beta = 2$) and one trained on high-temperature samples ($\beta = 0.5$) with appropriate reweighting factors. The right panel shows the corresponding
one-dimensional quantum potentials, also shifted by their minima, obtained by
differentiating the reference and learned free-energy potentials.
% \magenta{See \texttt{PaperCode/CoupledLemonSlice} for the code.}
}    \label{fig:NN-FreeEnergies}
\end{figure}

We estimate the free energy $F_{\beta}(\varphi)$ using force matching as discussed in Section \ref{sec:algorithmsFreeEnergy}. We also need to identify the coarse-grained diffusion term $\ba(\varphi)$. For our current example, in which the microscopic diffusion tensor $\BA$ is the identity matrix, we can calculate the local diffusion as
\begin{equation}
\ba_{\mathrm{loc}}(x, y) = 
\|\nabla\xi(x, y)\|^2 = \frac{1}{r^2},
\end{equation}
and consequently, the effective diffusion defined in \eqref{eq:effective_diff} reduces to
\begin{equation}
\label{eq:effective_diff_angular}
\begin{split}
a_\beta(\varphi)
&= 
\mathbb{E}_{\mu_\beta}
\left[
\frac{1}{r^2}
\, \Big|\,  \xi(X)=\varphi
\right].
\end{split}
\end{equation}  
We estimate this scalar function using the trigonometric representation and weighted least-squares procedure
described in Sec.~\ref{sec:algorithmsDiffusion}. The network architecture and training parameters are given in Table~\ref{tab:coupled-lemonslice-nn-force-matching} of the supplementary material. We consider two training data sources: direct simulation of the Langevin dynamics~\eqref{eq:langevin_sde} at the target temperature $\beta = 2$, or samples from a high-temperature simulation at $\beta = 0.5$. In the latter case, high-temperature samples need to be reweighted to the target equilibrium distribution when applying force matching and diffusion matching. Using the learned free energy and diffusion function, we then construct the one-dimensional quantum potential

\begin{equation}
V_{\mathrm{cg}}(\varphi)
=
\frac{\beta}{4}a_{\beta}(\varphi)
\left[F_{\beta}'(\varphi)\right]^{2}
-\frac{1}{2}\frac{d}{d\varphi}
\left[a_{\beta}(\varphi)F_{\beta}'(\varphi)\right].
    \label{eq:cg-potential-lemonslice} 
\end{equation}
The resulting free energies as well as the corresponding quantum potentials are shown in Fig.~\ref{fig:NN-FreeEnergies}. For comparison, we also include reference curves for $F_\beta$ and $a_\beta$, obtained by radial integration of the two-dimensional Boltzmann density. The reference quantum potential $V_{\mathrm{cg}}$ is then constructed from these quantities using \eqref{eq:cg-potential-lemonslice}, with the required derivatives approximated by finite differences.

\begin{figure}
    \centering
    \includegraphics[width=1\linewidth]{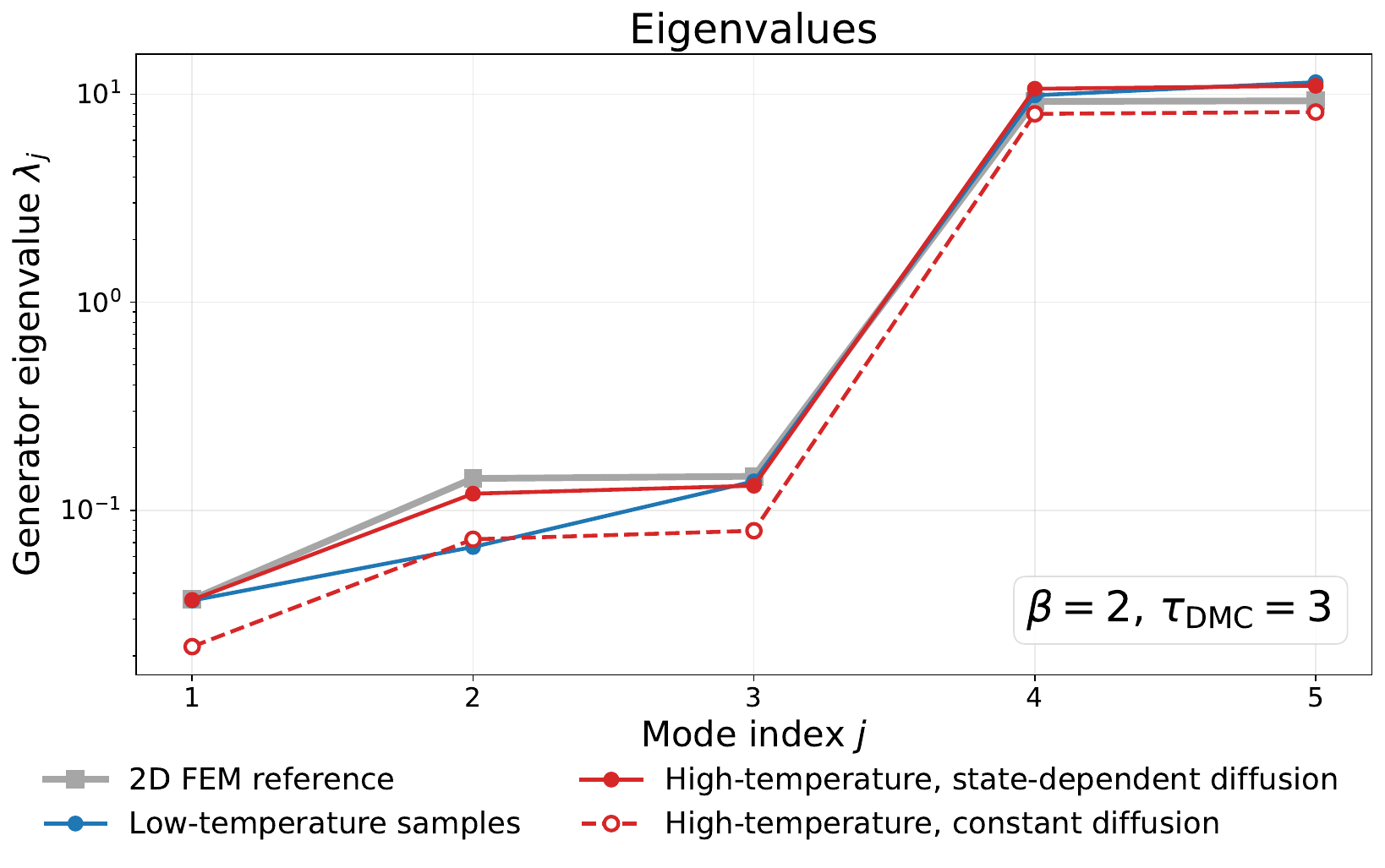}
    \caption{\textbf{Coupled lemon-slice eigenvalues}. Comparison of the leading generator eigenvalues $\lambda_j$ for the two-dimensional coupled lemon-slice system. Gray denotes the two-dimensional FEM reference, while blue and red denote the low-temperature-sample and high-temperature-plus-reweighting DMC+gEDMD estimates, respectively. Both solid curves use angle-dependent diffusion coefficients $\ba(\varphi)$ learned separately from their respective training samples, while the dashed red curve denotes the high-temperature reweighted estimate obtained using the constant diffusion $\ba_0$ defined in \eqref{eq:constant-diffusion}, computed with the same DMC walkers and weights.}
\label{fig:CoupledLemonSlice-EigenvaluesTimescalesErrors}
\end{figure}

With all the required pieces in place, we initialize $10^4$ walkers with angular coordinates sampled independently and uniformly between $-2.75$ and $2.75$ radians and propagate the resulting ensemble using the DMC algorithm with the coarse-grained Hamiltonian $\hcg$. The final walker positions are then used as training data for gEDMD, as before; see Table~\ref{tab:coupled-lemonslice-dmc-gedmd} for the precise DMC and gEDMD parameters. Fig.~\ref{fig:CoupledLemonSlice-EigenvaluesTimescalesErrors}
compares leading eigenvalues and timescales obtained via both training approaches with the two-dimensional FEM reference. Both eigenvalues and timescales are adequately reproduced, but using high-temperature samples with re-weighting improves accuracy compared to the low-temperature approach. Additionally, we include a high-temperature-reweighted estimate with the constant diffusion coefficient $a_0$, defined in
\eqref{eq:constant-diffusion}. This comparison indicates that the spatial dependence of the diffusion coefficient plays a bigger role in kinetic estimates than whether one uses high or low temperature samples.
  
This example shows that when the diffusion tensor is allowed to have a state dependency, the coarse-grained models learned from both low-temperature samples and the reweighted high-temperature samples reproduce the leading relaxation rates of the two-dimensional reference, with better agreement seen in the high-temperature case. The importance of this diffusion tensor construction is evident in the comparison between the two reweighted high-temperature estimates, in which using a constant diffusion tensor underestimates the slow rates even though both estimates use the same walkers and weights.

\subsection{Alanine Dipeptide}

% The alanine dipeptide data consist of a single \SI{500}{\nano\second} molecular dynamics simulation in explicit water, performed with GROMACS 2018.3~\cite{gromacs} using the \textcolor{red}{[force field]} force field and \textcolor{red}{[water model]} water at \SI{300}{\kelvin}. Positions and atomic forces were saved every \SI{0.2}{\pico\second}, giving $2.5 \times 10^{6}$ frames. From these we computed the backbone dihedrals $(\phi,\psi)$, the projected mean forces, and the mass-weighted diffusion tensor $\nabla\xi\,\BM^{-1}\nabla\xi^\top$ along the trajectory.

Alanine dipeptide is a minimal model system for metastable behaviour in molecular dynamics simulations. Its slow transitions are well described by the dihedral angles $\phi$ and $\psi$. Therefore, we will use the standard coarse-graining map $z:= \xi(x) = (\phi(x), \psi(x))^\top$ and study the proposed pipeline for this two-dimensional representation. Additionaly, to illustrate the flexibility of the framework with respect to the source of free-energy information, we use two distinct training data sets. In the first subsection, we employ an equilibrium molecular dynamics trajectory and learn the free energy by force matching. In the second, we opt for a shorter well-tempered metadynamics trajectory and reconstruct the free energy from the accumulated bias.

\subsubsection{Equilibrium molecular dynamics}
\begin{figure}
    \centering
\includegraphics[width=1\linewidth]{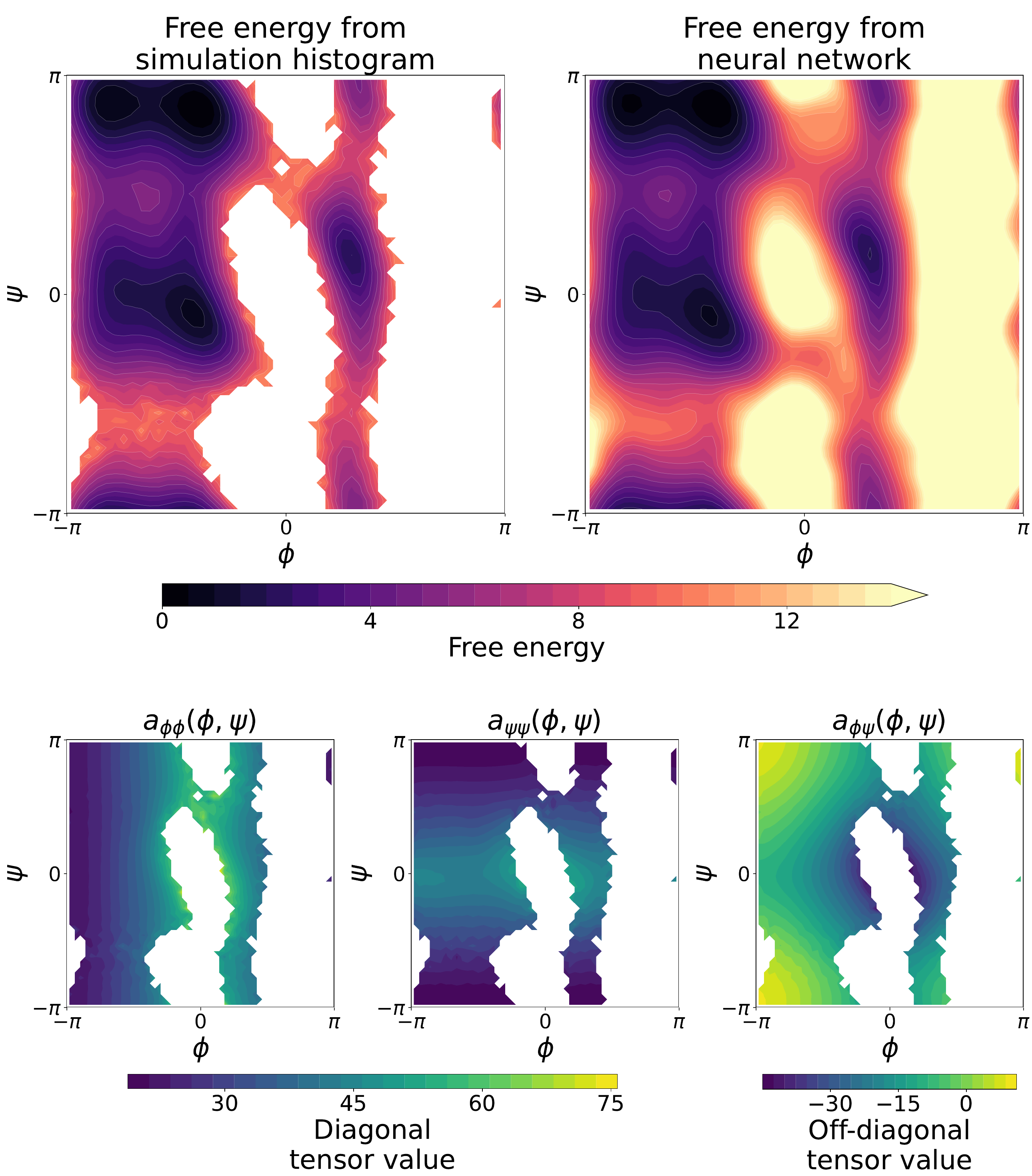}
    \caption{\textbf{Free-energy surfaces and effective diffusion tensor for alanine dipeptide.} The top row compares the empirical free energy $  \beta F(\phi,\psi)=-\log \nu(\phi,\psi) + C$, estimated using a two-dimensional histogram (left), with the neural-network learned free energy $F_\theta(\phi,\psi)$ over the full periodic domain (right). The bottom row shows the components of the state-dependent diffusion tensor $\ba(z)$: $\ba_{\phi\phi}$ (left), $\ba_{\psi\psi}$ (middle), and $\ba_{\phi\psi} = \ba_{\psi\phi}$ (right). White regions in the empirical and diffusion panels indicate bins containing no sampled configurations; the neural surface includes these regions. See Table~\ref{tab:alanine-sampling-fitting} for more information.}
    \label{fig:Alanine-FreeEnergy-and-Diffusion}
\end{figure}

The training data used is a $500\,\mathrm{ns}$ long equilibrium MD simulation at 300 K with details available in Ref.~\onlinecite{nateghi_kinetically_2025}.
As before, we represent the free energy using a neural network, following the force matching approach described in Sec.~\ref{sec:algorithmsFreeEnergy}. A comparison of the learned surface and a two-dimensional histogram of the MD simulation data is shown in the top row of Fig.~\ref{fig:Alanine-FreeEnergy-and-Diffusion}. We estimate the effective diffusion following Sec.~\ref{sec:algorithmsDiffusion}. For this example, we choose the microscopic diffusion tensor as $\BA=M^{-1}$, where $M$ is the diagonal atomic mass matrix. The local diffusion tensor therefore has components
\begin{equation}
    [\ba_{\mathrm{loc}}(\bx)]_{ij}
    =
    \nabla_{\bx}\xi_i(\bx)^\top
    M^{-1}
    \nabla_{\bx}\xi_j(\bx),
    \qquad i,j\in\{1,2\},
\end{equation}
with $\xi_1=\phi$ and $\xi_2=\psi$. We approximate the conditional expectation in \eqref{eq:effective_diff} by  partitioning the periodic $(\phi,\psi)$ domain into a $50\times 50$ grid of equal-width bins, and then averaging these local tensors over trajectory configurations within each of those bins. The components of the resulting binned estimate are shown in Fig.~\ref{fig:Alanine-FreeEnergy-and-Diffusion}.

To obtain the differentiable representation required by the coarse-grained quantum potential \eqref{eq:cg_quantum_potential}, we fit the binned estimates using a periodic Fourier expansion for each independent
component of the diffusion tensor, as discussed in Sec. \ref{sec:algorithmsDiffusion}, using
\begin{equation}
\begin{alignedat}{2}
\widehat a_{ij}(\phi,\psi)
&=
c_{ij,0}
+
\sum_{\mathbf k\in\mathcal K_m}
\Bigl[
&c_{ij,\bk}^{(c)}
\cos(k_\phi\phi+k_\psi\psi)
\\
&&\mathllap{{}+\,}
c_{ij,\bk}^{(s)}
\sin(k_\phi\phi+k_\psi\psi)
\Bigr],
\end{alignedat}
\label{eq:diffusion-fit}
\end{equation}
where $\mathcal{K}_m$ is the set of integer frequency pairs $\mathbf k=(k_\phi,k_\psi)$, with maximum frequency value of $m = 6$. For comparison, we also include the constant diffusion tensor $\ba_0$ defined in \eqref{eq:constant-diffusion}, computed from the same equilibrium trajectory.

\begin{figure}
    \centering
    \includegraphics[width=1\linewidth]{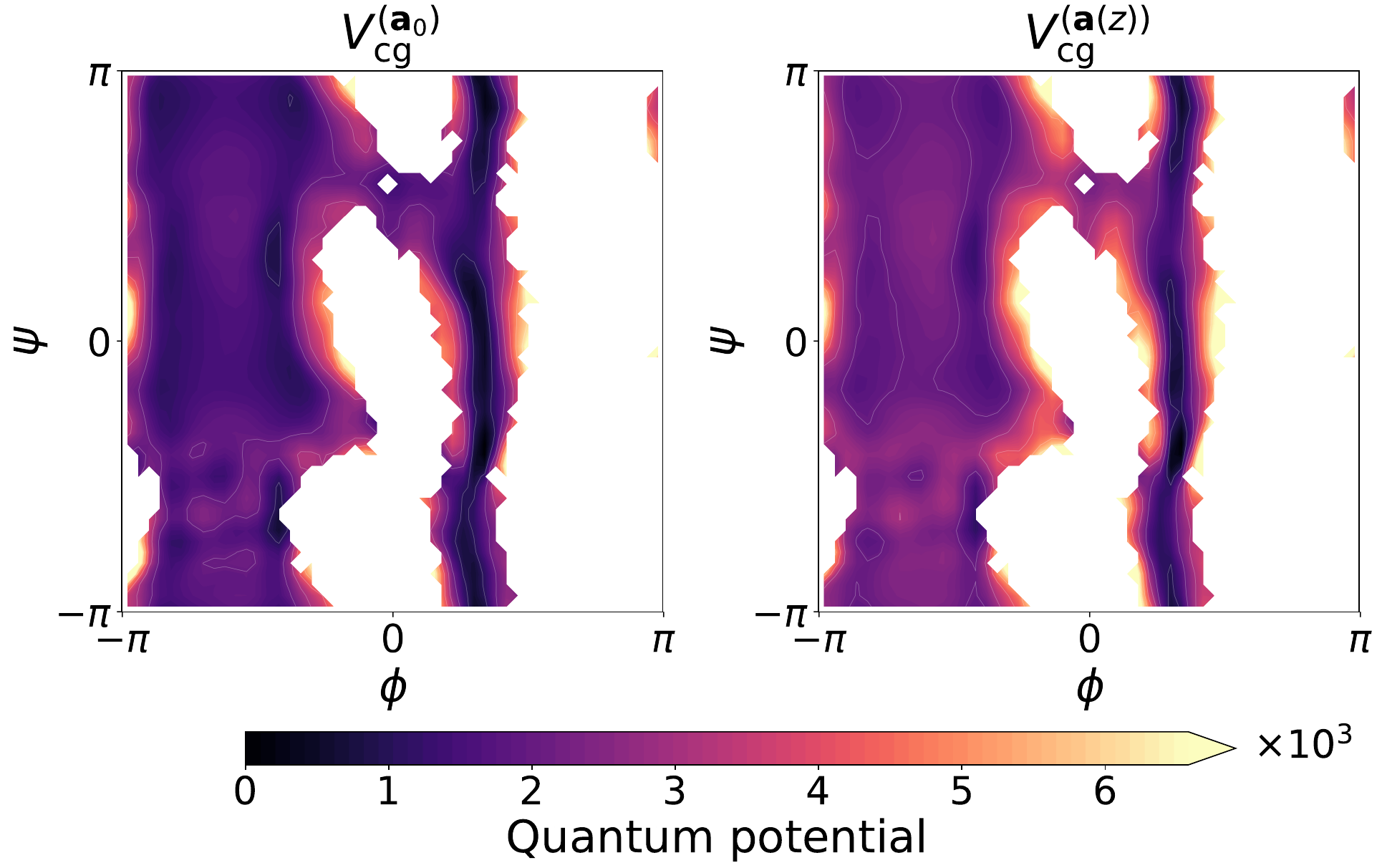}
  \caption{\textbf{Effect of the state-dependent diffusion on the Alanine Dipeptide quantum potential.}
The left panel shows the quantum potential $V_{\mathrm{cg}}^{(\ba_0)}$
obtained with the constant diffusion tensor $\ba_0$
defined in \eqref{eq:constant-diffusion}.
The right panel shows the potential $V_{\mathrm{cg}}^{(\ba(z))}$ obtained with the
fitted state-dependent diffusion tensor described in (\ref{eq:diffusion-fit}).
The figure shows that, despite having a similar magnitude, some additional spatial variation is captured by the state-dependent potential. White regions indicate bins with no data points.}
    \label{fig:QuantumPotentialComparison}
\end{figure}

Figure~\ref{fig:QuantumPotentialComparison} compares the resulting quantum potentials obtained from the same learned free energy, using either the constant baseline diffusion or the full state-dependent diffusion tensor. We note that both quantum potentials retain the overall topology of the molecular free energy surface, but again they possess additional local minima at the locations of saddle points for the original free energy. In addition, potentials $V_{\mathrm{cg}}$ display significantly stronger variations and steeper energetic barriers. Incorporating the state-dependent diffusion tensor does not affect the global shape of the potential, only the relative depth of its wells.

We initialize four independent populations of $5 \times 10^5$ walkers each by sampling both dihedral angles independently and uniformly between $-\pi$ and $\pi$, and evolve them using the DMC Algorithm~\ref{alg_dmc} up to $\tau_{\mathrm{DMC}} = 30$. After a burn-in period of $\tau_{\mathrm{DMC}}=15$, during which the walkers relax to the ground state, we use the samples generated over the remaining simulation time to assemble the generator matrix using gEDMD with appropriate reweighting, once more allowing us to identify the eigenvalues and timescales associated with the dynamics of the system.

\begin{figure}
    \centering
    \includegraphics[width=1\linewidth]{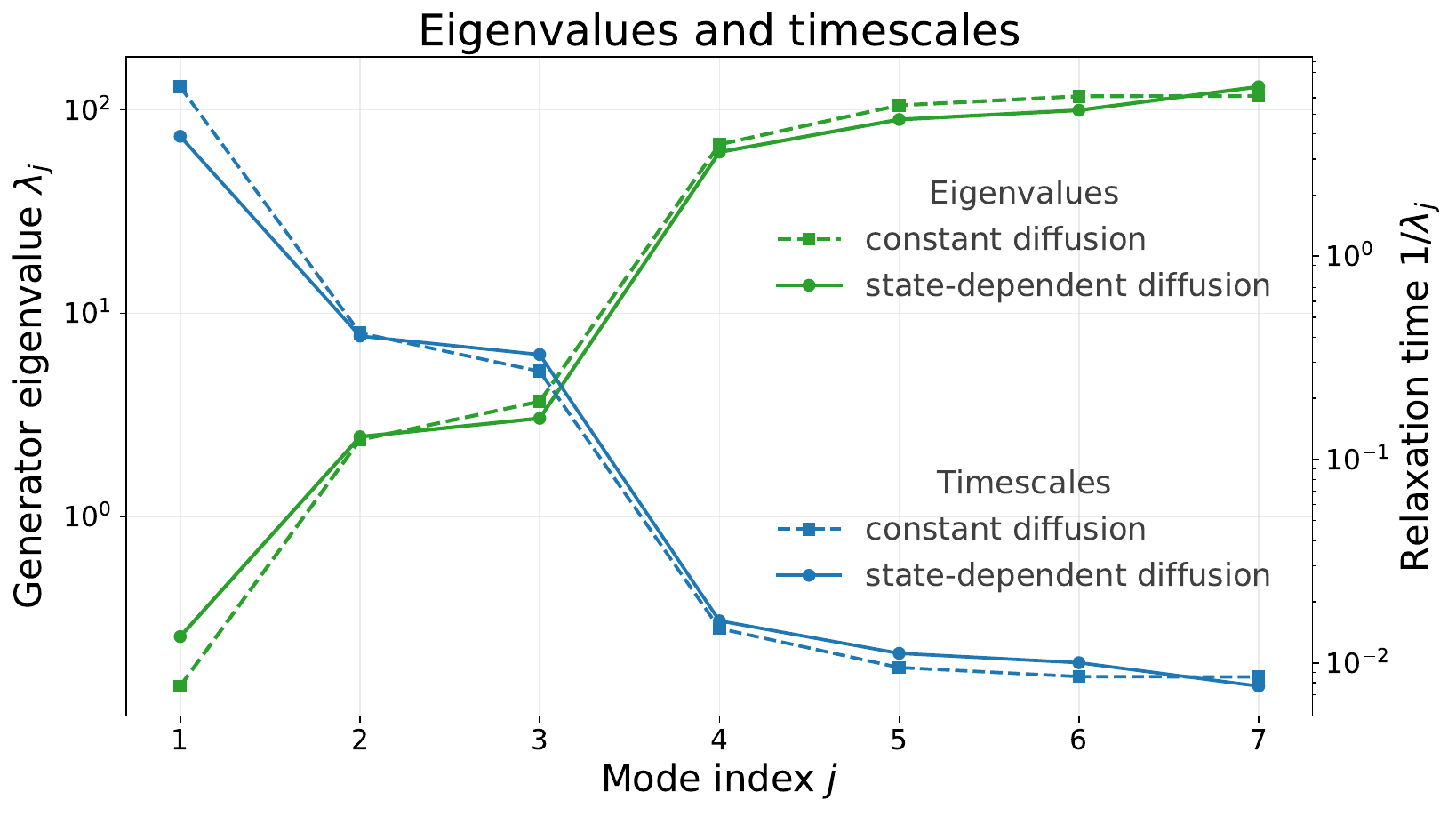}
    \caption{\textbf{Relaxation spectrum for alanine dipeptide.} Generator eigenvalues $\lambda_j$ (left axis) and corresponding relaxation timescales $t_j=1/\lambda_j$ (right axis) are shown for the state-dependent diffusion tensor $\ba(z)$ and the constant baseline $\ba_0$. See Table~\ref{tab:alanine-dmc-gedmd} for more information.} 
    \label{fig:AlanineDipeptide-RelaxationSpectrum}
\end{figure}

Fig.~\ref{fig:AlanineDipeptide-RelaxationSpectrum} shows the relaxation spectra obtained using both the constant and state-dependent diffusion tensors. We observe that, in terms of spectra, the spatial variation of the diffusion tensor mainly affects the slowest rate, which increases from $\lambda_1 = 0.147$ to $\lambda_1 = 0.258$ (approximately $75\%$), while none of the other eigenvalues change by more than $17\%$. Note that, as we chose the microscopic diffusion tensor corresponding to an overdamped Langevin dynamics in full space, the timescales are in re-scaled units and not directly comparable to direct estimates from the MD simulation data, see Ref.~\onlinecite{nateghi_kinetically_2025} for a detailed discussion. We can, however, compare their relative magnitudes, and observe close agreement with published references~\cite{nuske_efficient_2023,nateghi_kinetically_2025}: the slowest timescale, corresponding to the left-right transition along the $\phi$-angle, is about an order of magnitude larger than the two subdominant timescales, corresponding to transitions within the left and right free energy minima. Thus, we can confirm that the method recovers the dominant relaxation kinetics of alanine dipeptide. For a quantitative comparison of the timescales ratios, see Table~\ref{tab:alanine-ratios}.

\subsubsection{Well-tempered metadynamics}

To demonstrate that the proposed method is not restricted to a particular source of free-energy information, we now utilize a $20\,\mathrm{ns}$ well-tempered metadynamics simulation at $300\,\mathrm{K}$ produced with PLUMED, with the same dihedral angles $(\phi,\psi)$ as collective variables. This approach generates an estimate of the free-energy surface from the accumulated Gaussian hills, which we then represent by fitting a periodic Fourier expansion using the basis shown in \eqref{eq:diffusion-fit}, here with maximum frequency $m=10$, providing the differentiable representation required to construct the quantum potential~\eqref{eq:cg_quantum_potential}. 
The subsequent DMC sampling and gEDMD analysis proceed as in the equilibrium-data case.

\begin{figure}
    \centering
    \includegraphics[width=1\linewidth]{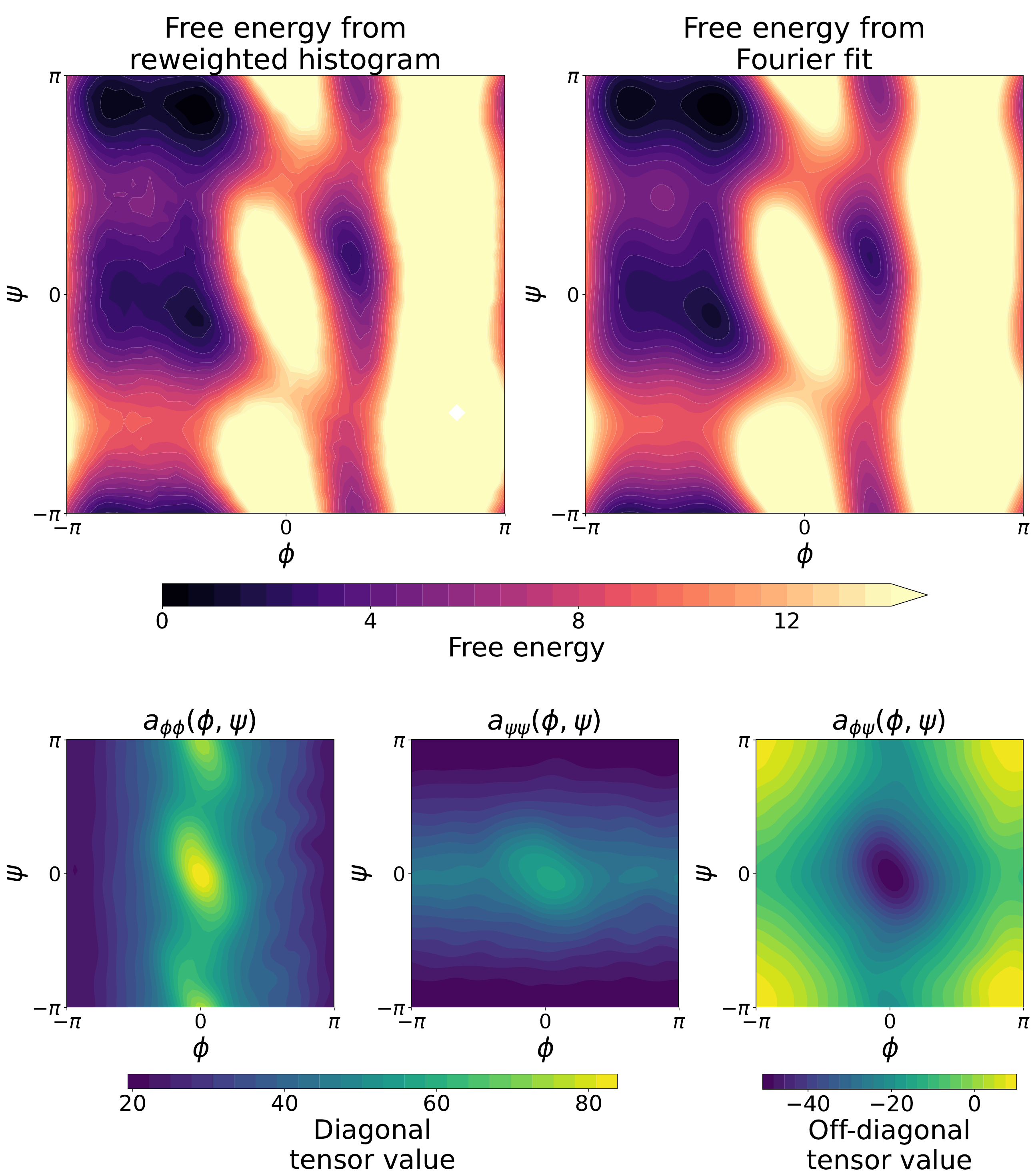}
    \caption{\textbf{Free-energy surfaces and effective diffusion tensor for alanine dipeptide from metadynamics.} The top row compares the free energy obtained from metadynamics after appropriate reweighting (left) to the fitted one using a Fourier expansion (right), with both surfaces shifted so that their minima are zero. The bottom row shows the fitted components of the state-dependent diffusion tensor $\ba(z)$ obtained from the metadynamics trajectory: $\ba_{\phi\phi}$ (left), $\ba_{\psi\psi}$ (middle), and $\ba_{\phi\psi}=\ba_{\psi\phi}$ (right), using the representation in \eqref{eq:diffusion-fit}. 
    }
    \label{fig:AlanineMetadynamics-FreeEnergy-and-Diffusion}
\end{figure}

Figure~\ref{fig:AlanineMetadynamics-FreeEnergy-and-Diffusion} illustrates the free energy estimated from the reweighted metadynamics histogram alongside the fitted Fourier representation, indicating that despite some differences, the major features of the energy landscape are qualitatively reproduced.

\begin{figure}
    \centering
    \includegraphics[width=1\linewidth]{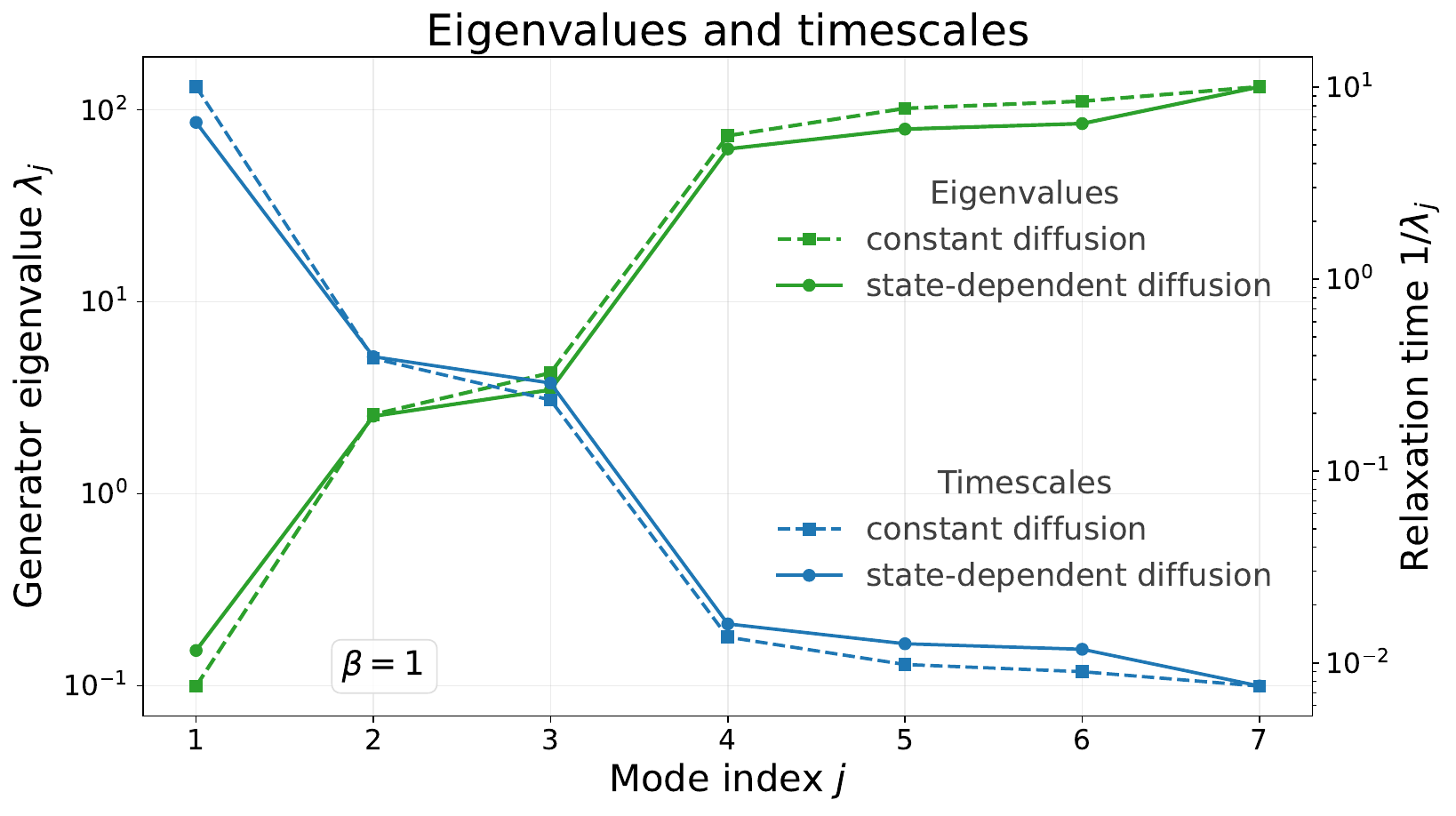}
\caption{\textbf{Relaxation spectrum for alanine dipeptide using metadynamics-derived free energy.} Generator eigenvalues $\lambda_j$ (left axis) and corresponding relaxation timescales $t_j=1/\lambda_j$ (right axis) obtained using either the state-dependent diffusion tensor $\ba(z)$ or the constant baseline $\ba_0$ as defined in \eqref{eq:constant-diffusion}. Green and blue solid curves with circles denote the state-dependent eigenvalues and timescales, respectively; green and blue dashed curves with squares denote the corresponding constant-diffusion estimates. See Table~\ref{tab:alanine-dmc-gedmd} for more information.}
    \label{fig:AlanineMetadynamics-RelaxationSpectrum}
\end{figure}

To further determine the quality of results obtained from metadynamics data, we compute the eigenvalues and corresponding relaxation timescales using two distinct diffusion models: the state-dependent tensor $\ba(z)$ and the constant baseline $\ba_0$.  For a fair comparison, we use the same gEDMD basis as in the previous example. The resulting spectra are shown in Fig.~\ref{fig:AlanineMetadynamics-RelaxationSpectrum}.

As before, the two diffusion tensor models produce similar relaxation spectra, but the slowest rate shows a significant dependency on the chosen diffusion model: for metadynamics, incorporating the state-dependent diffusion increases $\lambda_1$ by approximately $53\%$, from $0.100$ to $0.153$. Table~\ref{tab:alanine-ratios} compares the timescale ratios obtained with $\ba(z)$ for both free-energy models with the published EDMD analysis of a long equilibrium MD trajectory from Ref.~\onlinecite{nateghi_kinetically_2025}. 

\begin{table}
\centering
\sisetup{separate-uncertainty=true}
\caption{Timescale ratios for alanine dipeptide obtained using $\ba(z)$ with DMC+gEDMD from the metadynamics and force-matched MD free energies, compared with EDMD computed from a long MD trajectory. Errors are standard errors over four independent walker populations.}
\begin{tabular}{l S[table-format=1.4(3)] S[table-format=1.4(3)]}
\hline
 & {$t_2/t_1$} & {$t_3/t_1$} \\
\hline
MD, $\ba(z)$
 & 0.104 +- 0.008 & 0.085 +- 0.007 \\
Metadynamics, $\ba(z)$
 & 0.060 +- 0.004 & 0.044 +- 0.002 \\
EDMD~\cite{nateghi_kinetically_2025}
 & 0.0603 & 0.0403 \\
\hline
\end{tabular}
\label{tab:alanine-ratios}
\end{table}

The slight loss of accuracy observed for the MD results could be attributed to the limited amount of training data near the higher-valued areas of the free energy landscape, which then leads to a neural network representation that is poorly constrained near such regions. Metadynamics, on the other hand, is capable of obtaining  more information about the high free-energy barriers, which play a crucial role in determining the kinetics of the process. 

As the metadynamics trajectory is 25 times shorter than the $500\,\mathrm{ns}$ equilibrium trajectory used previously, it indicates that combining an enhanced sampling technique with the proposed DMC-based framework may be a promising route to estimating kinetic quantities without demanding long equilibrium trajectories.

\subsection{Deca-alanine} 

In this final example, we study the deca-alanine peptide, which consists of ten subsequent alanine residues. Its slowest dynamics corresponds to transitions between a helical ("folded") and an elongated ("unfolded") state, which involve the collective rearrangement of multiple dihedral angles, thus making it a significantly more complex test of our methodology than the previous examples. We describe the system using a 16-dimensional periodic coarse-grained space built from the backbone dihedral angles $(\phi_i,\psi_i)$ of the eight innermost residues, $i=2,\ldots,9$, excluding the terminal residues as in Ref.~\onlinecite{Feliks2016}. The training data is the long equilibrium simulation data set originally published in Ref.~\onlinecite{DecaAlanineFeliks}. Since the available data does not include forces, we opt for score matching~\cite{ScoreMatching2005} to learn the free energy in dihedral space and then refine the model by relative entropy minimization, as described
in Sec.~\ref{sec:algorithmsFreeEnergy}.
To complete the coarse-grained model, we once again test two distinct models for the diffusion tensor: a constant one as in \eqref{eq:constant-diffusion}, and a state-dependent diffusion governed by a scalar function $s(z)$, as in \eqref{eq:scalar-diffusion}:
\begin{equation}
\begin{split} 
   s(z) &= \left(
c_0
+
\sum_{j=1}^{16} c_j \cos z_j
+
\sum_{j=1}^{16} d_j \sin z_j \right).   \end{split}\label{eq:StateDependentDiffusion}
\end{equation}
% \begin{equation}
% \begin{split} 
%     \ba_s(z) &= \left(
% c_0
% +
% \sum_{j=1}^{16} c_j \cos z_j
% +
% \sum_{j=1}^{16} d_j \sin z_j \right) \ba_0,    \end{split}\label{eq:StateDependentDiffusion}
% \end{equation}
This trigonometric representation respects the periodicity of the dihedral angles and provides analytical derivatives that are cheap to evaluate within DMC. Note that we intentionally avoid a full tensor product of Fourier basis functions, sacrificing some expressiveness for a much smaller and cheaper to evaluate basis.

For this example, we employ the importance-sampled
DMC formulation described in
Sec.~\ref{sec:algorithms}, on the 16-dimensional CG-space, with the trial wave function
\begin{equation}
\psi_T(\bz)
=
\exp\left(-\frac{\beta}{2}F_\theta(\bz)\right),
\end{equation}
where $F_\theta$ is the fine-tuned free energy. Since the importance-sampling DMC will provide samples that come directly from the stationary distribution associated with $F_\theta$, no reweighting is needed.  

For all diffusion cases studied, we initialize four independent populations of $2.5 \times 10^4$ walkers each by sampling uniformly the walkers from the MD training data, so that the initial population reflects the empirical distribution of the training configurations. After a burn-in period of $\tau_{\mathrm{DMC}} = 20$, all four populations have relaxed to the desired equilibrium and the samples produced during the remaining simulation time are used to assemble the generator matrix via gEDMD. 
  
\begin{figure}
    \centering
    \includegraphics[width=1\linewidth]{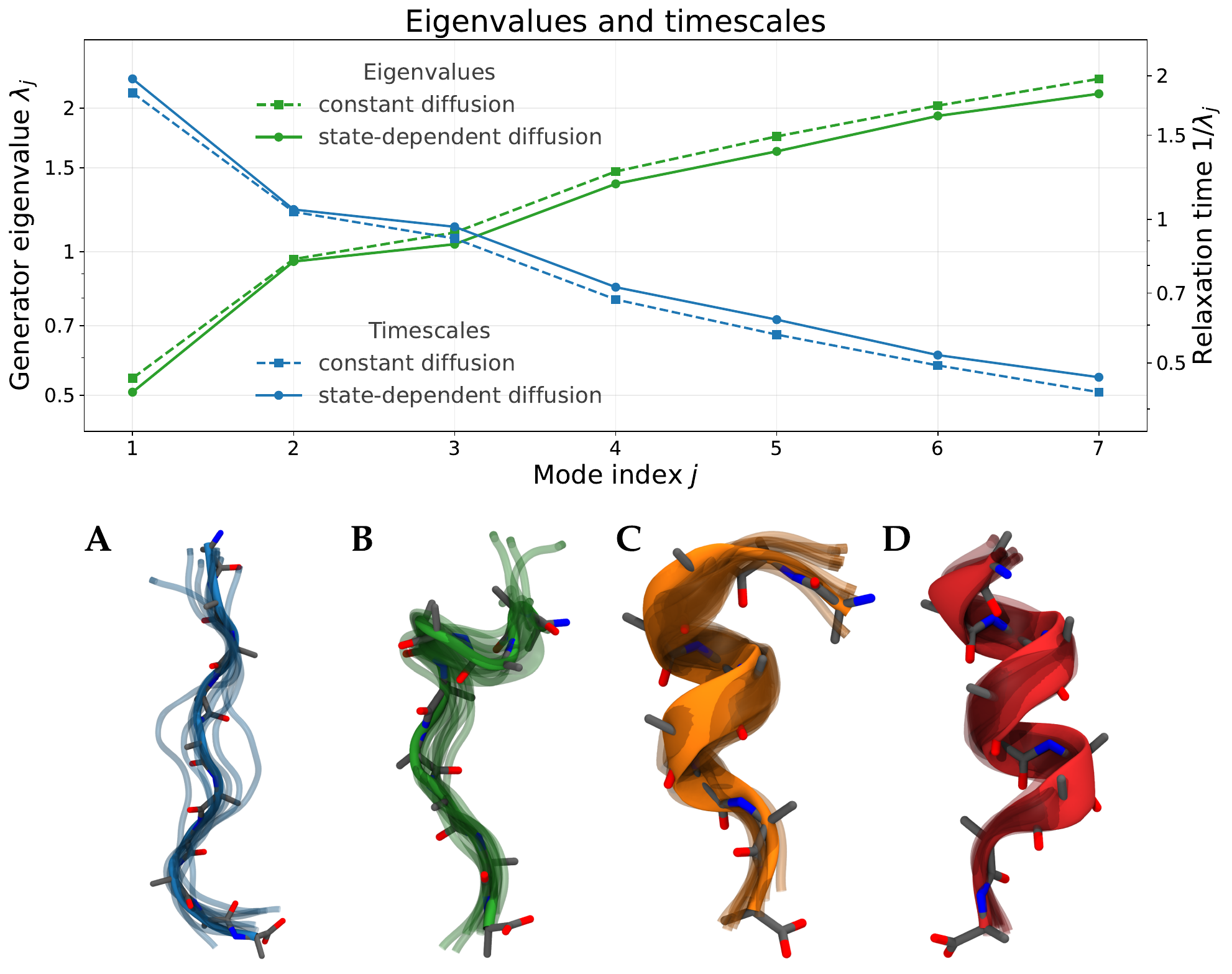}
        \caption{\textbf{Relaxation spectrum and representative structures for Deca-Alanine.}   Top: eigenvalues $\lambda_j$ (left axis) and relaxation timescales $1/\lambda_j$ (right axis) of the seven slowest nontrivial modes, obtained by gEDMD from the samples obtained via DMC, for both the constant (\ref{eq:constant-diffusion}) and the state-dependent diffusion model (\ref{eq:StateDependentDiffusion}). Both estimates use the same basis of 256 periodic Fourier functions of the backbone dihedral angles, as described in Table~\ref{tab:decaalanine-dmc-gedmd} of the supplementary material.
        Bottom (A--D): the four PCCA+ groups obtained from the constant eigenfunction and the three slowest eigenfunctions estimated from the constant-diffusion DMC samples. The structures shown are representative molecular dynamics configurations of each PCCA+ group, assigned according to their highest membership.  The highest-scoring configuration is drawn opaque with its heavy atoms; the remaining nine are transparent.
        }  \label{fig:DecaAlanineEigenvalues}
\end{figure}

Figure~\ref{fig:DecaAlanineEigenvalues} shows the leading relaxation rates and corresponding timescales for the two diffusion models, while the lower panels show representative MD configurations for the four groups identified by
PCCA+. These can be understood as a mostly unfolded group, two partially helical groups and a folded group; the two intermediate groups present similar overall structure but differ in which residues are helical.

For both models, the timescales ratios in Table~\ref{tab:decaalanine-ratios} lie between the estimates obtained via Markov State Models (MSM) and overdamped Langevin in Ref.~\onlinecite{nuske_efficient_2023}, suggesting that the proposed DMC+gEDMD approach correctly characterizes the slow relaxation timescales of deca alanine.

\begin{table}
\centering
\sisetup{separate-uncertainty=true}
\caption{Timescale ratios for deca-alanine obtained with DMC+gEDMD using the constant diffusion $\ba_0$ and the state-dependent diffusion $\ba(z)$, compared with the Markov state model and the overdamped Langevin model of Ref.~\cite{nuske_efficient_2023}. Errors are standard
errors over four independent walker populations.}
\begin{tabular}{l S[table-format=1.4(3)] S[table-format=1.4(3)]}
\hline
 & {$t_2/t_1$} & {$t_3/t_1$} \\
\hline
DMC+gEDMD, $\ba_0$
 & 0.563 +- 0.002 & 0.498 +- 0.002 \\
DMC+gEDMD, $\ba(z)$
 & 0.532 +- 0.002 & 0.492 +- 0.002 \\
MSM~\cite{nuske_efficient_2023}
 & 0.477 & 0.464 \\
Overdamped model~\cite{nuske_efficient_2023}
 & 0.593 & 0.523 \\
\hline
\end{tabular}
\label{tab:decaalanine-ratios}
\end{table}

\section{Discussion}

We presented a novel approach for studying stochastic systems by recasting the generator as a Hamiltonian, which enabled us to use quantum methods, such as DMC, to sample the corresponding ground-state wave function, and, after reweighting, to generate equilibrium configurations without relying on long physical molecular dynamics trajectories. With this Hamiltonian in place, we generated additional samples and employed gEDMD to identify the timescales governing the dynamics of the resulting model. For the molecular dynamics examples, this additional sampling took place in the coarse-grained space, after learning the model from atomistic simulation data. 

We used neural networks to construct the free energy by force matching or score matching, and a periodic Fourier expansion to represent the free energy reconstructed from metadynamics. These examples illustrated that the framework is agnostic with respect to how such objects are computed, provided that a sufficiently smooth representation is available. However, both the DMC algorithm and quantum potential require derivatives of the diffusion tensor — a nontrivial quantity once coarse-graining is considered. Since differentiation can often amplify errors, developing formulations that reduce the need for explicit derivatives or better control their behavior is an important direction for future work.
 
The larger molecular systems exemplified an important issue that appears in higher-dimensional settings: naive DMC can have decreased performance unless an appropriate trial wave function is selected, which improves sampling efficiency by directing walkers towards relevant regions and reducing fluctuations in the branching weights.

The agreement between MD and DMC spectral estimates supported the sampling and kinetic estimation procedure for the coarse-grained models. Additional samples can reduce statistical uncertainty, but cannot eliminate systematic errors in the learned free energy or diffusion tensor. Future work could therefore examine how these modeling errors affect the estimated relaxation rates and assess how faithfully the coarse-grained model reproduces the kinetics of the original molecular system.

\section*{Supplementary Material}

The supplementary material contains a proof of the conjugation formula in Proposition~\ref{prop:conjugation}, a derivation of the quantum potential for the two-dimensional lemon-slice system, and tables of the numerical parameters used in each of the numerical examples.

\section*{Acknowledgments}

During the preparation of this work, the authors employed ChatGPT (OpenAI) and Claude (Anthropic) to assist with coding and to improve the readability of the text. The authors reviewed and validated all the results and assume full responsibility for the content of this publication.

\section*{Author Declarations}

The authors have no conflicts to disclose.

\subsection*{Author Contributions}
 
\textbf{Luís Tadeu Nascimento Pires}: Conceptualization; Data curation; 
Formal analysis; Investigation; Methodology; Software; Validation; 
Visualization; Writing -- original draft; Writing -- review \& editing.

\textbf{Stefan Klus}: Conceptualization; Formal analysis; Methodology; Writing -- review \& editing.

\textbf{Feliks Nüske}: Conceptualization; Formal analysis; Methodology; 
Project administration; Supervision; Writing -- original draft; 
Writing -- review \& editing.

\subsection*{Data Availability}

The data and code associated with this paper are available in Zenodo at \url{https://doi.org/10.5281/zenodo.25295801} and GitHub at
\url{https://github.com/LT-NP/DMCKinetics}, respectively.

\bibliographystyle{unsrturl}
\bibliography{LogTransform}

% ---------------- Supplementary material ----------------
\clearpage
\onecolumngrid
\raggedbottom

% Restart the counters and number everything S1, S2, ...
\setcounter{section}{0}
\setcounter{equation}{0}
\setcounter{figure}{0}
\setcounter{table}{0}
\renewcommand{\thesection}{S\arabic{section}}
\renewcommand{\theequation}{S\arabic{equation}}
\renewcommand{\thefigure}{S\arabic{figure}}
\renewcommand{\thetable}{S\arabic{table}}
% Unique link targets, so S-links do not jump to main-text items
\renewcommand{\theHsection}{S\arabic{section}}
\renewcommand{\theHequation}{S\arabic{equation}}
\renewcommand{\theHfigure}{S\arabic{figure}}
\renewcommand{\theHtable}{S\arabic{table}}

\input{supplement}

\end{document}

%% file: commands.tex
\usepackage{amsmath,amsfonts,amssymb}
\usepackage{siunitx}
\usepackage{booktabs}

\usepackage{float}
\makeatletter
\let\newfloat\newfloat@ltx
\makeatother
\usepackage{algorithm}
\usepackage{algpseudocode} % or algorithmic / algorithmicx

\usepackage{adjustbox}

\newcommand{\R}{\mathbb{R}}                                     % real numbers
\newcommand{\pd}[2]{\frac{\partial#1}{\partial#2}}              % partial derivatives
\newcommand{\innerprod}[2]{\left\langle #1,\, #2 \right\rangle} % scalar product
\newcommand{\diff}{\mathrm{d}}                                   %'d' for integrals
\newcommand{\ts}{\hspace*{0.1em}}

\definecolor{dodgerblue}{RGB}{30,144,255}

\DeclareMathOperator*{\argmin}{arg\,min}

\newcommand{\cH}{\mathcal{H}}

\newcommand{\cL}{\mathcal{L}}
\newcommand{\cP}{\mathcal{P}}

\newcommand{\lcg}{\mathcal{L}_{\mathrm{cg}}}
\newcommand{\hcg}{\mathcal{H}_{\mathrm{cg}}}

\newcommand{\BA}{\mathbf{A}}
\newcommand{\BB}{\mathbf{B}}
\newcommand{\BC}{\mathbf{C}}

\newcommand{\BM}{\mathbf{M}}

\newcommand{\BX}{\mathbf{X}}

\newcommand{\BZ}{\mathbf{Z}}

\newcommand{\ba}{\mathbf{a}}

\newcommand{\bbf}{\mathbf{f}}

\newcommand{\bk}{\mathbf{k}}

\newcommand{\bv}{\mathbf{v}}

\newcommand{\bx}{\mathbf{x}}

\newcommand{\bz}{\mathbf{z}}

\newtheorem{theorem}{Theorem}[section]

\newtheorem{proposition}[theorem]{Proposition}
\newtheorem{definition}[theorem]{Definition}

%% file: sections/abstract.tex
Studying dynamical properties of molecular systems using molecular dynamics simulations is a challenging problem due to metastability: the transitions between long-lived states occur on timescales that require prohibitively long molecular dynamics simulations. Here, we map the generator of overdamped molecular dynamics to its quantum Hamiltonian counterpart, called the Witten Laplacian, using a logarithmic transformation. Employing Diffusion Monte Carlo as a sampler for the resulting quantum system, and with appropriate reweighting, we use these samples to construct a data-driven approximation of the Koopman generator. This allows us to recover important information about the classical dynamics, including the relaxation timescales of the metastable processes, while using only equilibrium samples.
We demonstrate the framework on systems of increasing complexity, from analytically tractable ones to a coarse-grained deca-alanine, thus demonstrating its applicability to higher-dimensional systems. Our results connect quantum Monte Carlo methods with data-driven approaches for the analysis of classical stochastic dynamics, establishing an alternative approach for the investigation of metastable systems.

%% file: supplement.tex
% Supplementary material: no preamble here, this file is \input by LogTransform.tex
\begin{center}
    \textbf{\large Supplementary Material for\\[2pt]
    ``Kinetic Analysis of Classical Molecular Dynamics using Quantum Monte Carlo''}\\[10pt]
    Lu\'is Tadeu Nascimento Pires, Stefan Klus, and Feliks N\"uske
\end{center}
\vspace{10pt}

\section{Proof of the Conjugation Formula in Proposition~\ref{prop:conjugation}}\label{SM:Proof1}

Invoking the divergence form of the generator, applying the product rule twice, and simplifying terms leads to the result:
\begin{align*}
    \cH \phi &= -e^{-\beta/2 V} \cL \left(e^{\beta/2 V} \phi\right) \\
    &= -\frac{1}{\beta}e^{\beta/2 V} \nabla \cdot \left[e^{-\beta V} \BA\nabla (e^{\beta/2 V}\phi) \right] \\
    &= -\frac{1}{\beta}e^{\beta/2 V} \nabla \cdot \left[e^{-\beta/2 V} \left(\BA \nabla \phi + \frac{\beta}{2}\phi\, \BA \nabla V \right) \right] \\
    &= -\frac{1}{\beta} \left[-\frac{\beta}{2}\nabla V^\top \BA \nabla \phi - \frac{\beta^2}{4}\phi \, \nabla V^\top \BA \nabla V \right] \\
    &\,- \frac{1}{\beta}\left[\nabla \phi^\top (\nabla \cdot \BA)  + \BA : \nabla ^2 \phi + \frac{\beta}{2}\nabla \phi^\top \BA \nabla V + \frac{\beta}{2}\phi\, \nabla V^\top (\nabla \cdot \BA) + \frac{\beta}{2}\phi\, \BA : \nabla^2 V \right] \\
    &= -\frac{1}{\beta}\nabla \cdot\left(\BA \nabla \phi \right) + \phi\left[\frac{\beta}{4} \nabla V^\top \BA \nabla V - \frac{1}{2} \nabla \cdot (\BA \nabla V) \right] \\
    &= -\frac{1}{\beta}\nabla \cdot\left(\BA \nabla \phi \right) + V_q \phi.
    \end{align*}

\section{Derivation of the Quantum Potential for the Lemon-Slice System}
\label{sec:QuantumLemonSlice}

The two-dimensional lemon-slice classical potential (\ref{eq:lemon_slice}) is given by
\begin{equation}
V(r,\phi)
=
\cos(4\phi)
+
\sec\left(\frac{\phi}{2}\right)
+
10(r-1)^2
+
\frac{1}{r}.
\label{eq:SM-lemon-potential}
\end{equation} 

For isotropic diffusion, the conjugate quantum
potential takes the form shown in Eq. (\ref{eq:langevin_quantum_potential}),

\begin{equation}
V_q
=
\frac{\beta}{4}|\nabla V|^2
-
\frac{1}{2}\Delta V. 
\end{equation}

In two-dimensional polar coordinates, this potential is written as 
\begin{equation}
V_q
=
\frac{\beta}{4} \left( \left(\frac{\partial V}{\partial r}\right)^2
+
\frac{1}{r^2}
\left(\frac{\partial V}{\partial \phi}\right)^2 \right)
-
\frac{1}{2} \left(\frac{\partial^2 V}{\partial r^2}
+
\frac{1}{r}\frac{\partial V}{\partial r}
+
\frac{1}{r^2}
\frac{\partial^2 V}{\partial \phi^2}\right). 
\label{eq:radial-cg-potential}
\end{equation}

The radial derivatives of the classical potential are
\begin{align}
\frac{\partial V}{\partial r}
&=
20(r-1)-\frac{1}{r^2},
\\
\frac{\partial^2 V}{\partial r^2}
&=
20+\frac{2}{r^3},
\end{align}
while the angular derivatives are
\begin{align}
\frac{\partial V}{\partial \phi}
&=
-4\sin(4\phi)
+
\frac{1}{2}
\sec\left(\frac{\phi}{2}\right)
\tan\left(\frac{\phi}{2}\right),
\\
\frac{\partial^2 V}{\partial \phi^2}
&=
-16\cos(4\phi)
+
\frac{1}{4}
\Bigg[
\sec\left(\frac{\phi}{2}\right)
\tan^2\left(\frac{\phi}{2}\right)
+
\sec^3\left(\frac{\phi}{2}\right)
\Bigg].
\end{align}

Substituting these expressions into
Eq.~\eqref{eq:radial-cg-potential}
yields the explicit quantum potential,
\begin{equation}
\begin{aligned}
V_q(r,\phi)
={}&
\frac{\beta}{4}
\Bigg[
\left(20(r-1)-\frac{1}{r^2}\right)^2  
+\frac{1}{r^2}
\Bigg(
-4\sin(4\phi)
+\frac{1}{2}
\sec\left(\frac{\phi}{2}\right)
\tan\left(\frac{\phi}{2}\right)
\Bigg)^2
\Bigg]
\\
&-\frac{1}{2}
\Bigg[
40-\frac{20}{r}+\frac{1}{r^3}
+\frac{1}{r^2}
\Bigg(
-16\cos(4\phi)  
+\frac{1}{4}
\Bigg[
\sec\left(\frac{\phi}{2}\right)
\tan^2\left(\frac{\phi}{2}\right)
+\sec^3\left(\frac{\phi}{2}\right)
\Bigg]
\Bigg)
\Bigg].
\end{aligned}
\nonumber
\label{eq:SM-lemon-quantum-explicit}
\end{equation}

% This was the original equation that I took from the main paper:
% \begin{equation}
% \begin{aligned}
% V_q(r,\phi)
% ={}&
% \frac{\beta}{4}
% \Bigg[
% \left(20(r-1)-\frac{1}{r^2}\right)^2
% \\
% &\qquad
% +\frac{1}{r^2}
% \Bigg(
% -4\sin(4\phi)
% +\frac{1}{2}
% \sec\!\left(\frac{\phi}{2}\right)
% \tan\!\left(\frac{\phi}{2}\right)
% \Bigg)^2
% \Bigg]
% \\
% &-\frac{1}{2}
% \Bigg[
% 40-\frac{20}{r}+\frac{1}{r^3} 
% +\frac{1}{r^2}
% \Bigg(
% -16\cos(4\phi)
% \\
% &\qquad\qquad
% +\frac{1}{4}
% \Bigg[
% \sec\!\left(\frac{\phi}{2}\right)
% \tan^2\!\left(\frac{\phi}{2}\right)
% +\sec^3\!\left(\frac{\phi}{2}\right)
% \Bigg]
% \Bigg)
% \Bigg].
% \end{aligned}
% \label{eq:quantum_lemon_slice}
% \end{equation}

\newpage

\section{Parameter Settings for Numerical Examples}

\subsection{One-dimensional double well}

\begin{table}[H]
    \centering
    \caption{Numerical settings for the one-dimensional double-well experiments.}
    \label{tab:DMCDoubleWellParameters}
    \small
    \renewcommand{\arraystretch}{1.2}
    \setlength{\tabcolsep}{6pt}
    \begin{tabular}{@{}lcc@{}}
        \toprule
        \makecell[l]{\textbf{Setting}}
    & \makecell{\textbf{Spectrum comparison}\\
                (Fig.~\ref{fig:eigenvaluesComparison})}
    & \makecell{\textbf{Convergence study}\\
                (Fig.~\ref{fig:DMC-Convergence})} \\
        \midrule
        \multicolumn{3}{@{}l}{\textbf{DMC sampling}} \\
        Trial wave function, \(\Psi_T\) & None & None \\
        Inverse temperature, \(\beta\)
            & \(2\) & \(\{0.8,\,1.0,\,1.2,\,1.4,\,1.6\}\) \\
        Number of walkers, \(N\)
            & \(10^4\) & \(10^3\) \\
        DMC time step, \(\Delta t\)
            & \multicolumn{2}{c@{}}{\(10^{-3}\)} \\
        Initial walker distribution
            & \multicolumn{2}{c@{}}{Uniform on \([-2.2,\,2.2]\)} \\
        Propagation times, \(\tau_{\mathrm{DMC}}\)
            & \(4\) & \(\{0.05,\,0.25,\,0.5,\,1.0,\,2.0\}\) \\
        Independent runs per setting
            & \(1\) & \(20\) \\
        \midrule
        \multicolumn{3}{@{}l}{\textbf{gEDMD}} \\
        Walker samples
            & \multicolumn{2}{c@{}}{Final walker population from each DMC run} \\
        Reweighting factor
            & \multicolumn{2}{c@{}}{\(w_l \propto e^{-\beta V(x_l)/2}\)} \\
            \graymidrule{2-3}
        Basis functions
            & \multicolumn{2}{c@{}}{%
                \begin{tabular}[c]{@{}c@{}}
                    One constant and \(M=120\) real random Fourier features \\[2pt]
                    \(\chi_0(x)=1\) \\
                    \(\chi_k(x)=\sqrt{2/M}\cos(u_k x+b_k),\quad k=1,\ldots,M\)
                \end{tabular}
              } \\
              \graymidrule{2-3}
        Frequencies
            & \multicolumn{2}{c@{}}{\(u_k\sim\mathcal{N}(0,\sigma^2),\quad \sigma=1.2\)} \\
        Random phases
            & \multicolumn{2}{c@{}}{\(b_k\sim\operatorname{Unif}[0,2\pi)\)} \\
        \bottomrule
        \end{tabular}
\end{table}

\subsection{Two-dimensional lemon slice potential}

\begin{table}[H]
    \centering
    \caption{Numerical settings for the two-dimensional lemon-slice experiments.}
    \label{tab:DMCReweightedGEDMDLemonSliceParameters}
    \small
    \renewcommand{\arraystretch}{1.2}
    \setlength{\tabcolsep}{6pt}
    \begin{tabular}{@{}lcc@{}}
        \toprule
        \makecell[l]{\textbf{Setting}}
            & \makecell{\textbf{Spectrum comparison}\\
                        {(Fig.~\ref{fig:LemonSlice-Eigenvalues&Timescales})}}
            & \makecell{\textbf{Convergence study}\\
                        (Fig.~\ref{fig:LemonSliceConvergence})} \\
        \midrule
        \multicolumn{3}{@{}l}{\textbf{DMC sampling}} \\
        Trial wave function, \(\psi_T\)
            & None & None \\
        Inverse temperature, \(\beta\)
            & \(1.0\) & \(\{0.8,\,1.0,\,1.2,\,1.4,\,1.6\}\) \\
        Number of walkers, \(N\)
            & \multicolumn{2}{c@{}}{\(10^3\)} \\
        DMC time step, \(\Delta t\) 
            & \multicolumn{2}{c@{}}{\(10^{-3}\)} \\
            \graymidrule{2-3}
        Initial walker distribution
            & \multicolumn{2}{c@{}}{%
                \makecell{\(\mathbf{x}_0=(r\cos\varphi,r\sin\varphi)\)\\
                          \(r=\max(0.25,R),\quad R\sim\mathcal{N}(1,0.12^2)\)\\
                          \(\varphi\sim\operatorname{Unif}[-\pi+0.08,\pi-0.08]\)}} \\
                          \graymidrule{2-3}
        Propagation times, \(\tau_{\mathrm{DMC}}\)
            & \(5.0\) & \(\{0.25,\,0.5,\,1.0,\,2.5,\,5.0\}\) \\
        Independent runs per setting
            & \(20\) & \(20\) \\
        \midrule
        \multicolumn{3}{@{}l}{\textbf{gEDMD}} \\
        Walker samples
            & \multicolumn{2}{c@{}}{Final walker population from each DMC run} \\
        Reweighting factor
            & \multicolumn{2}{c@{}}{\(w_l\propto e^{-\beta V(\mathbf{x}_l)/2}\)} \\
            \graymidrule{2-3}
        Basis functions
            & \multicolumn{2}{c@{}}{%
                \begin{tabular}[c]{@{}c@{}}
                    One constant and \(M=216\) Gaussian radial basis functions \\[2pt]
                    \(\chi_0(\mathbf{x})=1\) \\
                    \(\chi_k(\mathbf{x})=
                    \exp[-\|\mathbf{x}-\mathbf{c}_k\|^2/(2\sigma^2)],
                    \quad k=1,\ldots,M\)
                \end{tabular}
              } \\
              \graymidrule{2-3}
        Gaussian width, \(\sigma\)
            & \multicolumn{2}{c@{}}{\(0.40\)} \\
            \graymidrule{2-3}
        Gaussian centers
            & \multicolumn{2}{c@{}}{%
                \makecell{\(\mathbf{c}_k=(\rho\cos\theta,\rho\sin\theta)\)\\
                          \(\rho\in\{0.55,\,0.75,\,0.95,\,1.15,\,1.35,\,1.55\}\)\\
                          36 equally spaced angles in
                          \([-\pi+0.08,\pi-0.08]\) at each listed radius $\rho$}} \\ 
        \bottomrule
    \end{tabular}
\end{table}

\subsection{Coupled lemon slice potential}

\begin{table}[H]
    \centering
    \caption{Sampling and fitting settings for the coupled lemon slice free energies and quantum potentials shown in Fig.~\ref{fig:NN-FreeEnergies}.}
    \label{tab:coupled-lemonslice-nn-force-matching}
    \small
    \renewcommand{\arraystretch}{1.2}
    \setlength{\tabcolsep}{6pt}
    \begin{tabular}{@{}lcc@{}}
        \toprule
\textbf{Setting}
    & \makecell{\textbf{Low-temperature}}
    & \makecell{\textbf{High-temperature}} \\
\midrule
\multicolumn{3}{@{}l}{\textbf{Microscopic sampling}} \\
Langevin sampling inverse temperature
    & \(\beta_{\mathrm{low}}=2.0\)
    & \(\beta_{\mathrm{high}}=0.5\) \\
Number of overdamped Langevin trajectories
    & \multicolumn{2}{c@{}}{\(1\)} \\
Integration steps per trajectory
    & \multicolumn{2}{c@{}}{\(600{,}000\)} \\
Langevin time step
    & \multicolumn{2}{c@{}}{\(6\times10^{-4}\)} \\
Burn-in
    & \multicolumn{2}{c@{}}{\(20{,}000\) steps} \\
Sampling interval after burn-in
    & \multicolumn{2}{c@{}}{Every \(20\) steps} \\
Weights 
    & None ($\tilde{w}_i = 1$)
    & \(\widetilde w_i\propto
        \exp[-(\beta_{\mathrm{low}}-\beta_{\mathrm{high}})
              V_\varepsilon(\mathbf{x}_i)]\) \\
\midrule

       \multicolumn{3}{@{}l}{\textbf{Free energy fit}} \\
Method
    & \multicolumn{2}{c@{}}{Neural-network fit via force matching} \\
Network inputs
    & \multicolumn{2}{c@{}}{\(\{\sin(k\varphi),\cos(k\varphi)\}_{k=1}^{4}\)} \\
Network architecture
    & \multicolumn{2}{c@{}}{Five hidden layers of width \(256\), SiLU activation} \\ 
Data split
    & \multicolumn{2}{c@{}}{80\% training, 20\% validation}  \\
Optimizer
    & \multicolumn{2}{c@{}}{AdamW with weight decay \(10^{-6}\)} \\
Epochs and batch size
    & \multicolumn{2}{c@{}}{\(180\) epochs, \(2048\) samples per batch} \\ 
\midrule
       \multicolumn{3}{@{}l}{\textbf{Diffusion fit}} \\
Method
    & \multicolumn{2}{c@{}}{Weighted least squares with ridge regularization} \\
Fourier model
    & \multicolumn{2}{c@{}}{\(
        \widehat a_\beta(\varphi)
        = c_0 + \sum_{k=1}^{10}
          [c_k\cos(k\varphi)+d_k\sin(k\varphi)]
      \)} \\
Ridge parameter
    & \multicolumn{2}{c@{}}{\(10^{-10}\)}\\
\bottomrule
\end{tabular}
\end{table}

\begin{table}[H]
    \centering
    \caption{DMC and gEDMD settings for the coupled lemon-slice spectrum
    in Fig.~\ref{fig:CoupledLemonSlice-EigenvaluesTimescalesErrors}.}
    \label{tab:coupled-lemonslice-dmc-gedmd}
    \small
    \renewcommand{\arraystretch}{1.2}
    \setlength{\tabcolsep}{6pt}
    \begin{tabular}{@{}lc@{}}
        \toprule
        \textbf{Setting} & \textbf{Value} \\
        \midrule
        \multicolumn{2}{@{}l}{\textbf{DMC sampling}} \\
        Trial wave function, \(\psi_T\) & None \\
        Target inverse temperature, \(\beta\) & \(2.0\) \\
        Number of walkers, \(N\) & \(10^4\) \\
        DMC time step, \(\Delta t\) & \(5\times10^{-4}\) \\
        Initial walker distribution & Uniform on \([-2.75,2.75]\) \\
        Quantum potential evaluation
            & Linear interpolation on \(32{,}769\) points in \([-\pi,\pi]\) \\
        Propagation time, \(\tau_{\mathrm{DMC}}\) & \(3.0\) \\
        Independent DMC runs & \(1\) per model \\
        \midrule
        \multicolumn{2}{@{}l}{\textbf{gEDMD}} \\
        Walker samples & Final walker population from each DMC run \\
        Reweighting factor & \(w_l\propto e^{-\beta F_\theta(\varphi_l)/2}\) \\
        \graymidrule{2-2}
        Basis functions
            & \begin{tabular}[c]{@{}c@{}}
                  One constant and \(M=44\) Gaussian radial basis functions \\[2pt]
                  \(\chi_0(\varphi)=1\) \\
                  \(\chi_k(\varphi)=\exp[-(\varphi-c_k)^2/(2\sigma^2)],
                  \quad k=1,\ldots,M\)
              \end{tabular} \\
        \graymidrule{2-2}
        Gaussian width, \(\sigma\) & \(0.24\) \\
        Gaussian centers, \(c_k\) & Equally spaced on \([-2.75,2.75]\) \\
        \bottomrule
    \end{tabular}
\end{table}

\subsection{Alanine Dipeptide}
 
\begin{table}[H]
    \centering
    \caption{Sampling and fitting settings for alanine dipeptide.}
    \label{tab:alanine-sampling-fitting}
    \small
    \renewcommand{\arraystretch}{1.05}
    \setlength{\tabcolsep}{6pt}
    \begin{tabular}{@{}lcc@{}}
        \toprule
        \textbf{Setting}
            & \textbf{Equilibrium MD}
            & \textbf{Metadynamics} \\
        \midrule
        \multicolumn{3}{@{}l}{\textbf{Microscopic sampling}} \\
        Temperature
            & \multicolumn{2}{c@{}}{\(300\,\mathrm{K}\)} \\
        Simulation length
            & \(500\,\mathrm{ns}\)
            & \(20\,\mathrm{ns}\) \\
        Saving interval
            & \multicolumn{2}{c@{}}{\(0.2\,\mathrm{ps}\)} \\
        Bias
            & None
            & Well-tempered, bias factor \(10\) \\
        Initial hill height and width
    & --
    & \(1.0\,\mathrm{kJ/mol}\), \(0.2\,\mathrm{rad}\) \\
Hill deposition interval
    & --
    & \(0.2\,\mathrm{ps}\) \\
        \midrule
        \multicolumn{3}{@{}l}{\textbf{Free energy fit: equilibrium MD}} \\
        Method
            & \multicolumn{2}{c@{}}{Neural-network fit via force matching} \\ 
        Network inputs
            & \multicolumn{2}{c@{}}{\(\{\sin(k\phi),\cos(k\phi),\sin(k\psi),\cos(k\psi)\}_{k=1}^{5}\)} \\
        Network architecture
            & \multicolumn{2}{c@{}}{Five hidden layers of width \(256\), SiLU activation} \\
        Data split
            & \multicolumn{2}{c@{}}{90\% training, 10\% validation} \\ 
        Optimizer
            & \multicolumn{2}{c@{}}{AdamW with weight decay \(10^{-6}\), learning rate \(8\times10^{-4}\)} \\
        Epochs and batch size
            & \multicolumn{2}{c@{}}{\(5\) epochs, \(8192\) samples per batch} \\
        \midrule
        \multicolumn{3}{@{}l}{\textbf{Free energy fit: metadynamics}} \\
        Method
            & \multicolumn{2}{c@{}}{Least squares with ridge regularization} \\
        Fourier model
            & \multicolumn{2}{c@{}}{same form as Eq.~\eqref{eq:diffusion-fit} but with \(m=10\)} \\ 
        Ridge parameter
            & \multicolumn{2}{c@{}}{\(10^{-6}\)} \\
        \midrule
        \multicolumn{3}{@{}l}{\textbf{Diffusion fit}} \\
        Method
    & \multicolumn{2}{c@{}}{Weighted least squares with ridge regularization} \\  
        Fourier model
            & \multicolumn{2}{c@{}}{Eq.~\eqref{eq:diffusion-fit} with \(m=6\)} \\
        Ridge parameter
            & \multicolumn{2}{c@{}}{\(10^{-5}\)} \\
        \bottomrule
    \end{tabular}
\end{table}

\begin{table}[H]
    \centering
    \caption{DMC and gEDMD settings for the alanine dipeptide spectra in
    Figs.~\ref{fig:AlanineDipeptide-RelaxationSpectrum}
    and~\ref{fig:AlanineMetadynamics-RelaxationSpectrum}.}
    \label{tab:alanine-dmc-gedmd}
    \renewcommand{\arraystretch}{1.2}
    \setlength{\tabcolsep}{6pt}
    \begin{tabular}{@{}lcc@{}}
        \toprule
        \textbf{Setting}
            & \textbf{Equilibrium MD}
            & \textbf{Metadynamics} \\
        \midrule
        \multicolumn{3}{@{}l}{\textbf{DMC sampling}} \\
        Trial wave function, \(\psi_T\) & None & None \\
        Target inverse temperature, \(\beta\)
            & \multicolumn{2}{c@{}}{\(1\)} \\
        Number of walkers per run, \(N\)
            & \(5\times10^5\)
            & \(10^6\) \\
        DMC time step, \(\Delta t\)
            & \(1.62\times10^{-5}\)
            & \(1.41\times10^{-5}\) \\
        Initial walker distribution
            & \multicolumn{2}{c@{}}{Uniform on \([-\pi,\pi)^2\)} \\
        Quantum potential evaluation
            & \multicolumn{2}{c@{}}{Cubic spline interpolation on a \(192\times192\) grid} \\
        Propagation time, \(\tau_{\mathrm{DMC}}\)
            & \(30\)
            & \(40\) \\
        Burn-in
            & \(15\)
            & \(20\) \\
        Independent DMC runs
            & \(4\) & \(4\) \\
        \midrule
        \multicolumn{3}{@{}l}{\textbf{gEDMD}} \\
        Walker samples
            & \multicolumn{2}{c@{}}{Populations every \(0.05\) time units after burn-in} \\
        Reweighting factor
            & \multicolumn{2}{c@{}}{\(w_l\propto e^{-\beta F(\phi_l,\psi_l)/2}\)} \\
        \graymidrule{2-3}
        Basis functions
            & \multicolumn{2}{c@{}}{%
                \begin{tabular}[c]{@{}c@{}}
                    One constant and \(440\) Fourier functions \\[2pt]
                    \(\cos(k_\phi\phi+k_\psi\psi),\ \sin(k_\phi\phi+k_\psi\psi)\) \\
                    \(|k_\phi|,|k_\psi|\leq10\), one of each pair \(\pm\mathbf k\)
                \end{tabular}
              } \\
        \bottomrule
    \end{tabular}
\end{table}

\subsection{Deca-alanine Peptide}

\begin{table}[H]
    \centering
    \caption{Sampling and fitting settings for deca-alanine.}
    \label{tab:decaalanine-sampling-fitting}
    \small
    \renewcommand{\arraystretch}{1.05}
    \setlength{\tabcolsep}{6pt}
    \begin{tabular}{@{}lc@{}}
        \toprule
        \textbf{Setting: equilibrium MD} & \textbf{Value} \\
        \midrule
        \multicolumn{2}{@{}l}{\textbf{Microscopic sampling}} \\
        Temperature & \(300\,\mathrm{K}\) \\
        Simulation length & \(8\times500\,\mathrm{ns}\) \\
        Saving interval & \(5\,\mathrm{ps}\) \\ 
        \midrule
        \multicolumn{2}{@{}l}{\textbf{Free energy fit: score matching}} \\
        Method & Neural-network fit via score matching, Eq.~\eqref{eq:ScoreMatching} \\
        \graymidrule{2-2}
        Network inputs
            & \begin{tabular}[c]{@{}c@{}}
                  \(\{\sin(nz_j),\cos(nz_j)\}_{n=1}^{3}\), \(j=1,\ldots,16\) \\ 
                  and \(\{\sin(\mathbf k_m\cdot\mathbf z),\cos(\mathbf k_m\cdot\mathbf z)\}_{m=1}^{64}\),
                  \(\mathbf k_m\) random, \\ each involving 2--3 torsions 
              \end{tabular} \\
        \graymidrule{2-2}
        Network architecture & Two hidden layers of width \(64\), SiLU activation \\
        Data split & MD runs 1--5 training, 6--7 validation, 8 held out \\
        Optimizer & AdamW with weight decay \(10^{-4}\), learning rate \(5\times10^{-4}\) \\
        Epochs and batch size & \(25\) epochs of \(200\) steps, \(512\) samples per batch \\  
        \midrule
        \multicolumn{2}{@{}l}{{\textbf{Free energy fit: relative entropy refinement}}} \\
        {Method}
            & {Minimization of Eq.~\eqref{eq:RelativeEntropy}, starting from the score-matched network} \\
        Model samples
            &  \(10^5\) persistent DMC walkers, \(50\) steps between updates  \\
        {Optimizer}
            & Adam,  exponential learning rate decay from
      \(10^{-4}\) to \(10^{-5}\)\\
        {Updates and batch size}
            & {\(4000\) updates, \(32{,}768\) MD frames per batch} \\
        \midrule
\multicolumn{2}{@{}l}{\textbf{Diffusion fit}} \\ 
Method
    & Least squares with ridge regularization \\
Fourier model
    & Eq.~\eqref{eq:StateDependentDiffusion} \\
Fit data
    & \(31{,}250\) evenly spaced frames from MD runs 1--5 \\
Ridge parameter
    & \(10^{-2}\) \\
        \bottomrule
    \end{tabular}
\end{table}

\begin{table}[H]
    \centering
    \caption{DMC and gEDMD settings for the deca-alanine spectrum in
    Fig.~\ref{fig:DecaAlanineEigenvalues} and Table~\ref{tab:decaalanine-ratios}.}
    \label{tab:decaalanine-dmc-gedmd}
    \renewcommand{\arraystretch}{1.2}
    \setlength{\tabcolsep}{6pt}
    \begin{tabular}{@{}lc@{}}
        \toprule
        \textbf{Setting} & \textbf{Value} \\
        \midrule
        \multicolumn{2}{@{}l}{\textbf{DMC sampling}} \\
        Trial wave function, \(\psi_T\)
            & \(e^{-\beta F_\theta(\mathbf z)/2}\) \\
        Target inverse temperature, \(\beta\)
            & \(1\) \\
        Number of walkers per run, \(N\)
            & \(2.5\times10^4\) \\
        DMC time step, \(\Delta t\)
            & \(2.25\times10^{-4}\) \\
        Acceptance probability
            & Accept/reject by Eq.~\eqref{eq:dmc_acceptance} \\ 
        Initial walker distribution
            & MD frames of runs 1--5 \\ 
        Propagation time, \(\tau_{\mathrm{DMC}}\)
            & \(40\) \\
        Burn-in
            & \(20\) \\
        Independent DMC runs
            & \(4\) \\
        \midrule
        \multicolumn{2}{@{}l}{\textbf{gEDMD}} \\
        Walker samples
            & \makecell{\(2\times10^4\) fixed walkers per run, every \(1\) time unit after burn-in\\
                        {(\(2\times10^6\) samples in total)}} \\ 
        \graymidrule{2-2}
        Reweighting factor
            & None \\
        \graymidrule{2-2}
        Basis functions
            & \begin{tabular}[c]{@{}c@{}}
                  One constant and \(256\) trigonometric functions \\[2pt]
                  \(\cos(nz_j),\ \sin(nz_j)\), \(j=1,\ldots,16\), \(n=1,\ldots,4\) \\
                  \(\cos(a\phi_i+b\psi_i),\ \sin(a\phi_i+b\psi_i)\), \(i=2,\ldots,9\),
                  \(a\in\{1,2\}\), \(b\in\{\pm1,\pm2\}\)
              \end{tabular} \\
        \bottomrule
    \end{tabular}
\end{table}